\documentclass[11pt]{article}
\usepackage[letterpaper,margin=1in]{geometry}
\usepackage{lmodern}
\usepackage{microtype}
\usepackage[font=small,labelfont=bf]{caption}

\usepackage[T1]{fontenc}
\usepackage{graphicx}
\usepackage{amsmath,amssymb}
\usepackage{booktabs}
\usepackage{multirow}
\usepackage{array}
\usepackage{xcolor}
\usepackage[hidelinks]{hyperref}
\usepackage{url}
\usepackage{doi}

\usepackage{textcomp}
\usepackage[section]{placeins}  %

\newif\ifdraft \draftfalse
\ifdraft
  \newcommand{\todo}[1]{{\color{red}\textbf{[TODO: #1]}}}
  \newcommand{\new}[1]{{\color{orange}\textbf{[NEW RUN: #1]}}}
  \newcommand{\budget}[1]{\marginpar{\tiny\color{gray}#1}}
\else
  \newcommand{\todo}[1]{}
  \newcommand{\new}[1]{}
  
  \newcommand{\budget}[1]{}
\fi

\newcommand{\keywords}[1]{\par\medskip\noindent\textbf{Keywords:} {\def\and{\unskip, }#1}}
\begin{document}

\title{Timestamp Leakage in\\ Flow-Based Intrusion Detection Datasets:\\ Root Cause, Prevalence, and Impact}
\author{Kamrul Hasan\\[2pt]
\normalsize Information Sciences and Technologies, Grand Valley State University\\
\normalsize Allendale, MI, USA\\
\normalsize \texttt{hasanka@gvsu.edu}}
\date{}

\maketitle

\begin{abstract}
Flow-based intrusion detection datasets are usually cleaned by dropping identifiers and the timestamp
column. We show that this does not remove capture time, and measure what the remaining time does to
detection results. We define five channels through which time reaches flow features and audit six public
releases. The four audited releases from one provider (BCCC) all carry a fault of the NTLFlowLyzer flow meter, also reported in
concurrent work: when a flow direction holds a single packet, its inter-arrival-time statistics contain
that packet's absolute Unix time. This affects 38--75\% of flows. Re-extracting a day of CIC-IDS2017
from packets reproduces the leak, and patching only this fault removes it. On identical splits with leaky and fixed features, the
leak distorts results in both directions. At a 1\% false-positive rate, XGBoost's detection of unseen
attacks rises from 13.7\% to 58.6\% on one release and falls from 93.7\% to 23.6\% on another. The sign
depends on when the held-out attacks were captured, and one release is almost unaffected, so leaky results
cannot be corrected afterwards. On our main testbed, tree ensembles exploit the leak under every input
transform we tried, and neural models only under a quantile transform. Fixing the leak does not
remove the capture schedule: benign traffic recorded during attacks remains distinguishable in four of
the six releases, and detectors exploit this in two. We contribute a leak checker, a reporting checklist and
a leak-free unseen-attack baseline for the testbed.
\end{abstract}


\section{Introduction}
\label{sec:intro}

Most network intrusion detection research trains on flow records: per-connection statistics computed
by a flow meter from captured packets. Public datasets of such records are built by running attacks and
background traffic in a testbed, and they are almost always recorded on a schedule, with each attack in
its own time window. Capture time is therefore close to a label. The standard defence is to drop the
timestamp and identity columns before training~\cite{arp2022dos}. Whether time survives in the
\emph{remaining} features is rarely checked.

\begin{figure}[!htbp]
\centering
\includegraphics[width=0.86\textwidth]{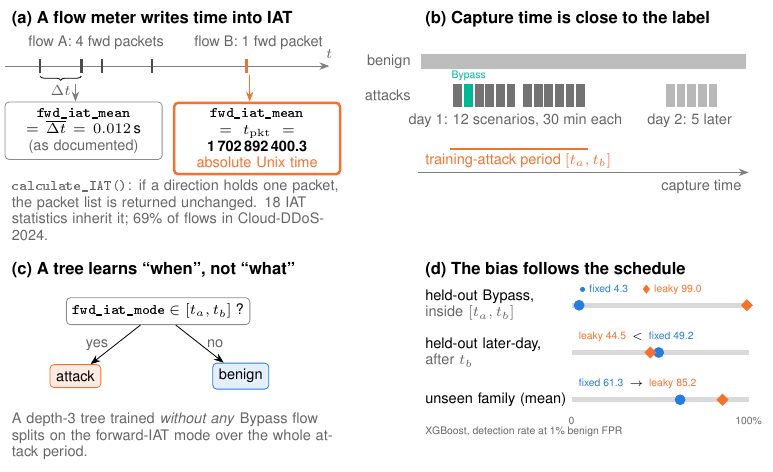}
\caption{The problem. (a) For a flow direction with a single packet, NTLFlowLyzer writes the packet's absolute
Unix time into every IAT statistic. (b) Each attack was captured in its own window, so capture time is close to
the label. (c) A tree trained without any Bypass flow splits on a time interval. (d) On
Cloud-DDoS-2024, the leak inflates held-out attacks captured inside the training-attack period and deflates those
captured later (XGBoost, detection rate at 1\% benign FPR).}
\label{fig:problem}
\end{figure}

We study this question, starting from a fault in the NTLFlowLyzer flow meter: when a flow direction holds a
single packet, its inter-arrival-time (IAT) statistics contain that packet's absolute capture time
(Fig.~\ref{fig:problem}). Concurrent work, flowlint~\cite{pietikainen2026flowlint}, reports the same fault in
BCCC-CIC-IDS2017 and BCCC-CSE-CIC-IDS2018 and warns that a model could read the attack schedule from it, but
does not measure the effect on detectors. We measure it, on four releases, three of which flowlint does not
examine. The question matters for published results: of 25 detection studies we found that use
NTLFlowLyzer features, none reports dropping the IAT columns (Section~\ref{sec:related}).

Our contributions are:
(i) a taxonomy of five channels through which capture time reaches flow features~(Section~\ref{sec:taxonomy}),
and an audit of six public releases, which finds the fault in all four audited BCCC releases, in 38--75\% of
flows~(Section~\ref{sec:audit});
(ii) a controlled measurement with leaky and fixed features on identical splits: the leak inflates
unseen-attack detection on two releases (XGBoost: 61.3\% to 85.2\% and 13.7\% to 58.6\%), deflates it on a
third (93.7\% to 23.6\%) and barely changes the fourth, depending on the capture
schedule~(Section~\ref{sec:leak});
(iii) evidence that schedule confounding survives the fix: benign traffic recorded during attacks stays
distinguishable in four of six releases, and detectors exploit it in two~(Section~\ref{sec:confound});
(iv) causal confirmation: re-extracting a day of CIC-IDS2017 from packets reproduces the leak, and
patching only this fault removes it~(Section~\ref{sec:rootcause}); and
(v) a leak-free unseen-attack baseline for our main testbed,
BCCC-cPacket-Cloud-DDoS-2024~\cite{shafi2024cloudddos}~(Section~\ref{sec:baseline}), with a checklist and a
leak checker for any flow CSV~(Section~\ref{sec:checklist}).

This is the extended version of a five-page paper under review~\cite{hasan2027satc}, which covers part of this ground on Cloud-DDoS-2024: the
taxonomy, the leaky-versus-fixed comparison, confounding after the fix, the unseen-attack baseline and the checklist.
It also reports the fault in BCCC-CIC-IDS2017, without measuring its effect on detectors there. New here are the
six-release audit, the effect on detectors for three more releases, the injection study and the model and
input-transform sweep, the confounding tests on five more releases, and the re-extraction from packets with and
without the patch.

\section{Background: Flow Meters and Dataset Capture}
\label{sec:background}

\textbf{Flow meters.} A flow meter groups packets that share source and destination address, ports and
protocol into one record and summarises them as statistics. CICFlowMeter, first released as
ISCXFlowMeter~\cite{drapergil2016vpn,lashkari2017tor}, and NTLFlowLyzer~\cite{ntlflowlyzer2025} work offline on
packet captures and treat a flow as bidirectional: the first packet sets the forward direction, and a flow ends at
a TCP teardown or a timeout. nProbe exports NetFlow records; the release we use adds start and end times and IAT
statistics~\cite{luay2025netflow}. The meters differ in what they compute (from 47 usable features in the NetFlow
release we audit to 320 in the largest NTLFlowLyzer one), but all of them describe timing.

\textbf{Inter-arrival times.} The inter-arrival time (IAT) is the gap between consecutive packets, summarised per
flow and per direction by its mean, minimum, maximum and further statistics. Meters reach it by subtracting
absolute packet times, so an absolute time exists at some point in every implementation. A direction with $n$
packets has $n-1$ gaps. With a single packet the IAT is \emph{undefined}, and the meter must choose what to
write: CICFlowMeter writes 0, NTLFlowLyzer the packet's own time (Section~\ref{sec:taxonomy}). This is not a rare
corner case: 38--75\% of the flows in the four NTLFlowLyzer releases have a one-packet direction, among them
scan probes, unanswered SYNs and split-off final ACKs (Section~\ref{sec:rootcause}).

\textbf{How the datasets are captured.} Public intrusion datasets are recorded in a testbed. Benign traffic is
generated or collected throughout, and attacks are launched by script, usually one at a time, so that flows can be
labelled by address and time. Table~\ref{tab:datasets} lists the six releases we study. In the three CIC-style
captures and cPacket-IDS-2026 nearly every attack has its own window of minutes to hours. IoT-Bot-2024 is assembled
from captures of single devices and malware samples~\cite{garcia2020iot23} taken months apart, so its classes differ
by session. NF-UNSW-NB15-v3 is the exception: a traffic generator~\cite{moustafa2015unsw} mixed all nine
attack classes into both of its capture sessions, so time says little about the attack class.

\begin{table}[!htbp]
\centering
\caption{The six releases audited. Rows: flows in the release (the audit reads 5\%). Capture: first to last flow, from
the release's own timestamps. Schedule: how the attacks are placed in time.}
\label{tab:datasets}
\footnotesize
\setlength{\tabcolsep}{3.2pt}
\begin{tabular}{@{}>{\raggedright\arraybackslash}p{3.66cm} l r >{\raggedright\arraybackslash}p{2.59cm} >{\raggedright\arraybackslash}p{4.46cm}@{}}
\toprule
Release & Meter & Rows & Capture & Attack schedule \\
\midrule
Cloud-DDoS-2024~\cite{shafi2024cloudddos} & NTLFlowLyzer & 0.70\,M & 14--19 Dec 2023 & 17 scenarios, one 30-min window each, on 2 days \\
BCCC-CIC-IDS2017~\cite{bcccdatasets,sharafaldin2018cicids} & NTLFlowLyzer & 2.44\,M & 3--7 Jul 2017 & one window each, mostly under 1.5\,h (botnet 7\,h), on 4 days \\
cPacket-IDS-2026~\cite{bccc2026cpacketids} & NTLFlowLyzer$^a$ & 161\,M & 15 Sep--2 Oct 2025 & 23 attack labels, 0.3--5\,h each, 22--30 Sep \\
IoT-Bot-2024~\cite{niktabe2026iotbot} & NTLFlowLyzer & 106\,M & Jul 2018--Sep 2019 & by session: Mirai Dec--Mar, Gafgyt one day in Sep \\
CSE-CIC-IDS2018~\cite{sharafaldin2018cicids} & CICFlowMeter & 16.2\,M & 14 Feb--2 Mar 2018 & most attacks in one window on one of 10 days \\
NF-UNSW-NB15-v3~\cite{luay2025netflow} & nProbe & 2.37\,M & 22 Jan, 17--18 Feb 2015 & all 9 classes throughout both sessions \\
\bottomrule
\end{tabular}

\smallskip\footnotesize $^a$ Listed as ``NetFlowLyzer''; identified by its columns and the one-packet rule
(Section~\ref{sec:rootcause}).
\end{table}

\textbf{What can go wrong.} We do not consider an attacker who evades a detector. The threat is to the
\emph{evaluation}: an artefact of how the data were recorded lets a detector score well, or badly, for a reason that
will not exist in deployment, where attacks do not come in the windows of the training capture. We call a feature
\emph{leaky} if its value reveals when a flow was captured beyond what the traffic itself would reveal.

\section{How Capture Time Reaches Flow Features}
\label{sec:taxonomy}

Table~\ref{tab:taxonomy} lists five channels. Only T1 is removed by the usual cleaning step.
\textbf{T1, explicit time} is the timestamp column and any start or end time. Name filters miss some of them:
NF-UNSW-NB15-v3 ships \texttt{FLOW\_START\_MILLISECONDS}, which a filter for \texttt{timestamp} or \texttt{date}
lets through.
\textbf{T2, sentinel leak}: a flow meter writes an absolute time where a relative quantity is undefined,
for example an inter-arrival time of a single packet. The feature keeps its name and meaning for most
flows, so nothing flags it.
\textbf{T3, monotone proxies}: values that grow with time, such as row or flow indices, file order, IP
identification or TCP timestamp options. In Cloud-DDoS-2024 the row number follows capture time almost
perfectly (Spearman $\rho=0.999$), so a kept index column is a clock.
\textbf{T4, schedule confounding}: when each attack runs in its own window, anything that drifts during
the capture (the benign service mix, load, network state) correlates with the label. No column can be
dropped to remove it. In IoT-Bot-2024, the capture time of a benign flow is predictable with $R^2=0.96$ even without the
leaking IAT columns, mostly from its header bytes and initial TCP window.
\textbf{T5, split-induced}: random splits place temporally adjacent flows of one attack session in both
training and test, a form of temporal snooping~\cite{arp2022dos,pendlebury2019tesseract}. In Cloud-DDoS-2024
this alone is worth 8 points of detection rate (Section~\ref{sec:audit}).
Leakage of this kind is common across applied ML~\cite{kapoor2023leakage}; flow datasets are
particularly exposed because their capture schedules are coarse and their feature sets are large.

\begin{table}[!htbp]
\centering
\caption{Channels through which capture time reaches flow features.}
\label{tab:taxonomy}
\footnotesize
\setlength{\tabcolsep}{2.5pt}
\begin{tabular}{@{}l p{3.46cm} c p{3.39cm}@{}}
\toprule
Channel & Example & Survives\,drop & Test \\
\midrule
T1 explicit & timestamp, start time & no & name filter \\
T2 sentinel & NTLFlowLyzer IAT of a single packet & yes & scan for epoch values \\
T3 monotone & flow index, IP ID & yes & time correlation \\
T4 schedule & benign mix in attack windows & yes & in- vs.\ out-of-window benign \\
T5 split & same session in train and test & n/a & time-blocked split \\
\bottomrule
\end{tabular}
\end{table}

\textbf{A T2 leak in NTLFlowLyzer.} NTLFlowLyzer~\cite{ntlflowlyzer2025} computes inter-arrival times by
replacing each packet time with its difference to the next and dropping the last element. Its helper
does this only when a direction holds more than one packet; with exactly one packet it returns the list
unchanged, so the ``inter-arrival time'' is that packet's absolute Unix time~\cite{ntlflowlyzersrc}
(found independently in concurrent work~\cite{pietikainen2026flowlint}; Section~\ref{sec:rootcause}). The
mean, minimum, maximum, median, mode and total of forward, backward and all-packet IATs inherit it: 18
features. The code was unchanged in the latest commit we inspected (May 2026). BCCC lists NTLFlowLyzer as
the flow meter of BCCC-CIC-IDS2017, BCCC-CSE-CIC-IDS2018 (about 46 million flows) and
BCCC-Aposemat-Bot-IoT-2024~\cite{bcccdatasets}, as well as of our testbed. Section~\ref{sec:audit} shows that all four BCCC
releases we could audit carry the leak, and Section~\ref{sec:rootcause} confirms its cause.

\section{Method: Audit and Controlled Measurement}
\label{sec:method}

\begin{figure}[!htbp]
\centering
\includegraphics[width=0.86\textwidth]{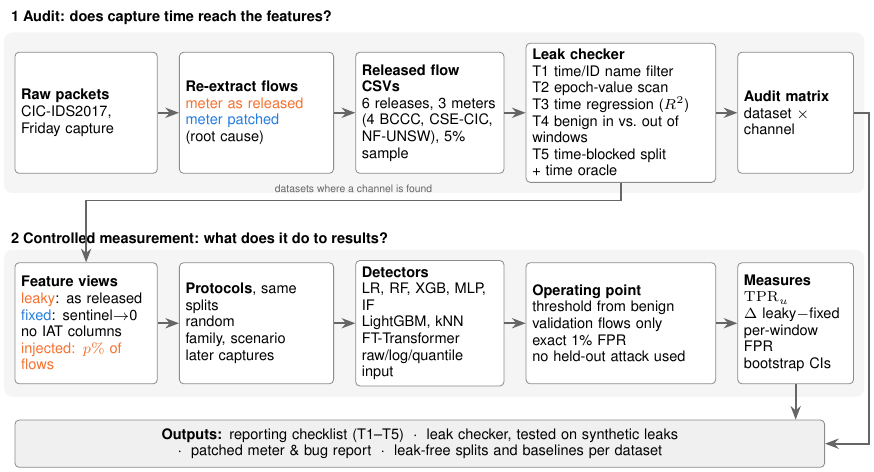}
\caption{Method. Stage 1 audits each dataset for the five channels; stage 2 measures, on identical splits, what a
channel found in stage 1 does to detection results. Orange marks where capture time enters or is written on purpose.}
\label{fig:pipeline}
\end{figure}

The study has two stages (Fig.~\ref{fig:pipeline}). Stage 1 asks whether capture time reaches the features of a
release, and through which channel. Stage 2 takes a channel found in stage 1 and measures what it does to detectors,
by changing only the leaked values and keeping everything else fixed.

\subsection{Stage 1: the leak checker}
\label{sec:checker}

The checker reads a random 5\% of the rows of a release, finds the label and time columns, and removes
identity, time and label columns. It keeps numeric columns that are at least half filled and not constant.
One test covers each channel of Table~\ref{tab:taxonomy}. Classifiers in this stage are histogram gradient
boosting with 200 iterations, trained and tested on random halves of at most 400,000 flows.

\textbf{T1} lists columns whose names or values are times and reports those that a usual name filter misses.
\textbf{T2} scans every feature for values that, read as s, ms, \textmu s or ns, fall inside the capture period
$\pm$30 days. The range comes from the release itself: a fixed range is fragile, and an earlier version of our checker
that started at $1.5\times10^9$\,s (14 July 2017) missed the whole leak in BCCC-CIC-IDS2017, captured a week
before. A value in range may still be a large counter, so a flow counts as leaking only if the value equals the flow's
\emph{own} capture time within one hour, after a constant clock offset (the median difference, rounded to 15 minutes)
and allowing one further hour for daylight saving. A column is suspect if this holds for at least 0.1\% of its values.
The strength of the leak is the detection rate from the suspect columns alone, as released and with the epoch values
set to 0.
\textbf{T3} computes Spearman's $\rho$ between every feature and capture time, and the $R^2$ of a depth-10 regression
tree that predicts capture time from all features, on up to 100,000 benign flows. Benign flows span the capture, so a
high $R^2$ means that the features carry time and not the label.
\textbf{T4} marks 5-minute bins with at least two attack flows as attack windows and trains a classifier to tell benign
flows inside from benign flows outside them, with equal numbers of both per hour of day.
Section~\ref{sec:confound} extends this test with placebo windows and retraining.
\textbf{T5} compares a detector on a random half split with one on a split that assigns whole 10-minute blocks
to training or test. Longer blocks can swallow an attack's entire window and turn the test into an
unseen-attack holdout, so we do not read them as T5.
The \textbf{time oracle} predicts the label from capture time alone. It bounds what any time leak could
give: a high value is the precondition for harm, not a leak in itself.
Detection rates in this stage use the threshold that gives 1\% FPR on the benign test flows; stage 2 is stricter.

\subsection{Stage 2: controlled measurement}
\label{sec:measure}

\textbf{Feature views.} Each release is used in up to four versions that share rows and splits. \emph{Leaky} is the
release as published. \emph{Fixed} sets epoch values in the IAT columns to 0 (undefined, as CICFlowMeter writes it) and
other implausible values ($>10^6$\,s) to missing. \emph{No-IAT} drops these columns. \emph{Injected} writes a flow's own
capture time into the fixed data for a chosen share $p$ of flows (Section~\ref{sec:leak}). Missing values are
filled with training medians.

\textbf{Main testbed.} BCCC-cPacket-Cloud-DDoS-2024~\cite{shafi2024cloudddos} has 700,776 NTLFlowLyzer flows with
324 columns and labels for 17 attack scenarios and seven benign services plus untagged benign traffic. We
drop 59,106 Suspicious flows, leaving 413,199 benign and 228,469 attack flows, and drop identity and time
fields and constant columns, leaving 313 features. Benign traffic spans six days; each attack scenario was
captured in its own 30-minute window on two consecutive days.

\textbf{Other releases.} On the other three leaky releases we use all 2.44\,M flows of BCCC-CIC-IDS2017 (six attack
families), 2.41\,M of the 5\% sample of IoT-Bot-2024 (Mirai capped at 1\,M; two families), and every attack flow of
cPacket-IDS-2026 (51,039) with 2\,M benign flows (four families, one per attack tool or tool group). Families
follow the release's own labels.

\textbf{Protocols.} \emph{Random}: stratified 70/10/20 split. \emph{Family holdout}: one of four attack
families (Table~\ref{tab:families}) is removed from training and validation and forms the unseen test
set, next to a fixed 20\% benign slice and 20\% of the known families. The grouping is by attack
mechanism; clustering scenarios by feature profile does not reproduce it (adjusted Rand index 0.02), so
we also use \emph{scenario holdout} (one of 17 scenarios) and a \emph{later-day holdout} (the five
scenarios of the second attack day, trained on the first day's twelve), which need no grouping. On the other releases
the \emph{later-capture holdout} plays this role: Friday's attacks (BCCC-CIC-IDS2017), March 2019 Mirai
(IoT-Bot-2024) and the last quarter of the attack flows (cPacket-IDS-2026) are held out.

\begin{table}[!htbp]
\centering
\caption{Attack families of the testbed (flows). Italics: captured on the second attack day.}
\label{tab:families}
\footnotesize
\setlength{\tabcolsep}{3pt}
\begin{tabular}{@{}l p{6.92cm} r@{}}
\toprule
Family & Scenarios & Flows \\
\midrule
SYN     & SYN, Valid-SYN, Flag-SYN, Flag-SYN-ACK, \textit{Flag-OSYN, Flag-OSYNP, Flag-SYN-TFO, Flag-SYN-TIME} & 37,793 \\
ACK/RST & Flag-ACK, Flag-ACK-PSH, Flag-MIX, \textit{Flag-RST-ACK} & 27,026 \\
Bypass  & TCP-BYPass-V1 & 138,368 \\
Misc    & Killall-v2, Killer-TCP, TCP-Control, TCP-IGMP & 25,282 \\
\bottomrule
\end{tabular}
\end{table}

\textbf{Detectors.} Logistic regression (LR, signed-log features), random forest (RF, 300
trees), XGBoost (up to 1,000 trees of depth 8, early stopping), an MLP (two layers of 256, signed-log
features) and a benign-only Isolation Forest (IF, 300 trees), with settings fixed before any holdout result.
Classes are reweighted to balance. Training is capped at 50,000 flows per label on the testbed and at 200,000 on the
other releases, where all benign flows share one label. The transform sweep adds LightGBM (up to 2,000 trees of 127
leaves), $k$-NN (100,000 training flows) and an FT-Transformer (three blocks of width 96).

\textbf{Metric.} Each detector's threshold is set on \emph{benign validation
flows} so that their FPR is exactly 1\% (randomized tie-breaking); no held-out attack is used. The metric
is the detection rate of the held-out attacks at that threshold, $\mathrm{TPR}_u$~\cite{sarhan2023zeroshot},
averaged over three seeds; 95\% confidence intervals come from a 1,000-replicate bootstrap over attack and
benign validation flows.

\section{Auditing Public Datasets}
\label{sec:audit}

\begin{figure}[!htbp]
\centering
\includegraphics[width=0.86\textwidth]{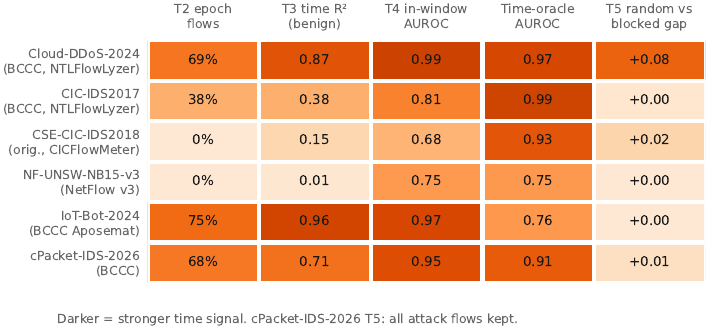}
\caption{Audit matrix: each dataset against each channel (5\% sample per release). T2: flows with an epoch value in a feature; T3: $R^2$ of benign capture time from the features; T4: AUROC of benign flows inside vs.\ outside attack windows (hour-matched); time oracle: AUROC of the label from capture time alone; T5: TPR@1\%FPR on a random minus a 10-minute-blocked split (cPacket-IDS-2026: all attack flows kept).}
\label{fig:audit}
\end{figure}

We ran the checker on six releases: four from BCCC (our testbed Cloud-DDoS-2024, CIC-IDS2017 and
IoT-Bot-2024, built with NTLFlowLyzer, and cPacket-IDS-2026, listed as built with ``NetFlowLyzer'', whose 347 columns match NTLFlowLyzer's and which follows its one-packet
rule exactly, Section~\ref{sec:rootcause}), the original CICFlowMeter release of CSE-CIC-IDS2018 and
the NetFlow~v3 release of UNSW-NB15, reading a 5\% sample of each (between 32 thousand and 8 million flows;
Fig.~\ref{fig:audit}).

\textbf{T2.} All four BCCC releases carry the sentinel: the IAT columns hold each flow's own capture time
in Cloud-DDoS-2024 (69\% of flows), BCCC-CIC-IDS2017 (38.5\%), cPacket-IDS-2026 (68\%; 95\% of attack flows)
and IoT-Bot-2024 (75\%: 89\% of its benign file, 100\% of Gafgyt and 69\% of Mirai flows, in the 12 forward and all-packet IAT
columns; backward IATs only in 0.02\%, as its flows rarely have a one-packet backward direction). The epoch values are UTC while the timestamp column is local time in Toronto, so the two differ by
a whole number of hours, and the number changes with daylight saving: in IoT-Bot-2024 the benign and Mirai
files, captured in winter, are 5\,h apart and the Gafgyt file, captured in September 2019, 4\,h (per-flow
correlation 1.0). A check that allows a single constant offset per column therefore misses part of the leak;
ours also accepts a one-hour shift, and found no IoT-Bot-2024 flow on the diagonal before that change.
Neither CICFlowMeter (CSE-CIC-IDS2018) nor nProbe (NF-UNSW-NB15-v3) writes absolute times into features; the
NetFlow release does, however, ship its start and end times as \texttt{FLOW\_START/END\_MILLISECONDS},
which the usual \texttt{timestamp|date} drop filter misses (T1).
The epoch values matter for detection. In BCCC-CIC-IDS2017 the 12 affected columns alone detect 97\% of attacks at a
1\% false-positive rate, and 76\% once the epoch values are set to 0. They also carry most of the time signal: benign
capture time is predictable with $R^2=0.38$ from all features and $R^2=0.05$ without these columns. In cPacket-IDS-2026 the 18 IAT columns alone detect 45\% of attacks at a
1\% false-positive rate, and 4\% once the epoch values are set to 0.

\begin{figure}[!htbp]
\centering
\includegraphics[width=0.8\textwidth]{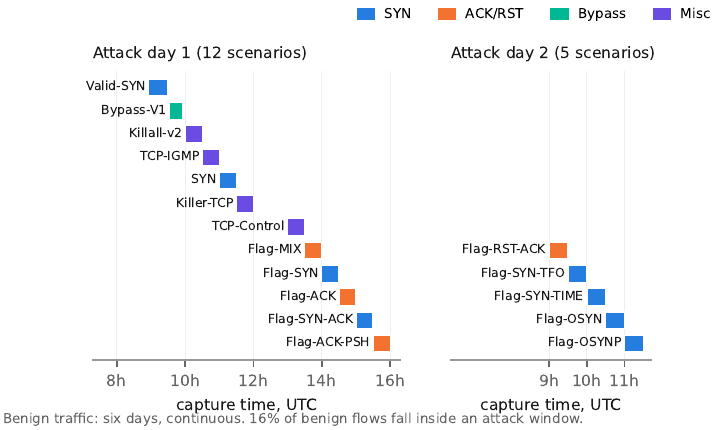}\\[2pt]
\includegraphics[width=0.8\textwidth]{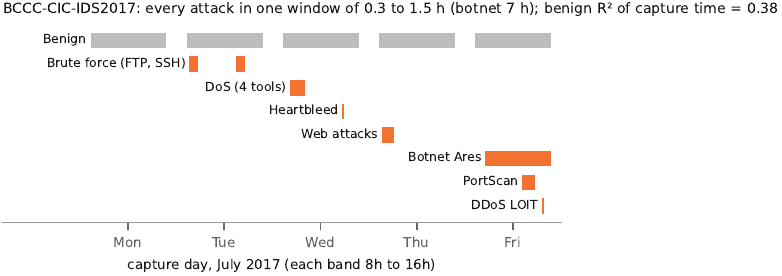}
\caption{Capture schedules. Top: Cloud-DDoS-2024, every scenario in its own 30-minute window on two days.
Bottom: BCCC-CIC-IDS2017, every attack in one window on one of five days.}
\label{fig:schedules}
\end{figure}

\textbf{T3--T5 and the time oracle.} In most releases attacks follow a schedule (Fig.~\ref{fig:schedules}). Capture time alone predicts the label with AUROC 0.91--0.99 in the three
CIC-style releases and cPacket-IDS-2026, 0.76 in IoT-Bot-2024 (its Gafgyt traffic was captured on one day
in September 2019, after all other traffic: AUROC 1.0 for that class) and 0.75 in NF-UNSW-NB15-v3. Benign
traffic inside attack windows is separable from benign traffic outside them (hour-of-day matched AUROC
0.68--0.99). Part of this is the sentinel and ordinary drift: with both controlled for, a
window-specific difference remains in four of the six releases (Section~\ref{sec:confound}). A random split inflates detection at 1\% false positives by 8
points over a 10-minute time-blocked split on Cloud-DDoS-2024 and by at most 2 points on the others. For
cPacket-IDS-2026, whose attacks are rare (0.03\% of flows), we kept every attack flow and the same 5\% of
benign flows (51,039 attack flows, 23 attacks each in its own 0.3--5\,h window); the gap is under 1 point.
A 5\% sample with only 2,533 attack flows had suggested 38 points, so a time-blocked comparison needs enough
attack flows per block to be read at all.

\textbf{Data quality.} Timestamps are not always usable: 295 sampled IoT-Bot-2024 rows (and a handful
elsewhere) hold values without a date (e.g.\ \texttt{17:11.3}, apparently spreadsheet-mangled) or outside
1995--2035; the checker excludes them from time-based tests. The CSE-CIC-IDS2018 timestamps use a 12-hour clock
without an AM/PM marker: every sampled time lies between 01:00 and 12:59, and the Hulk attack, run at
13:45~\cite{cse2018page}, appears at 01:45. Windows on this release stay contiguous, but their order within a day does
not. Auditing all six releases took between 40\,s and
about 40\,min per release on 8 cores, dominated by reading the CSVs (279\,GB for cPacket-IDS-2026, read inside
its zip archives).

\section{What a Timestamp Leak Does}
\label{sec:leak}

In the testbed, 18 IAT features hold epoch seconds for 69\% of flows. A depth-3 decision tree trained
without any Bypass flow splits on the forward-IAT mode at an interval spanning the whole attack period,
and so ``detects'' the held-out family without having seen anything like it.

\begin{table}[!htbp]
\centering
\caption{Detection rate (\%) at 1\% benign FPR with the leaky and the fixed IAT features, same
splits and exact-FPR thresholds. Family: mean $\mathrm{TPR}_u$ over the four held-out families;
Bypass: that fold alone; Later-day: the five second-day scenarios held out. Means of three seeds.}
\label{tab:leak}
\footnotesize
\setlength{\tabcolsep}{3.2pt}
\begin{tabular}{@{}l cc cc cc cc@{}}
\toprule
& \multicolumn{2}{c}{Random} & \multicolumn{2}{c}{Family} & \multicolumn{2}{c}{Bypass} & \multicolumn{2}{c}{Later-day} \\
\cmidrule(lr){2-3}\cmidrule(lr){4-5}\cmidrule(lr){6-7}\cmidrule(lr){8-9}
Model & leaky & fixed & leaky & fixed & leaky & fixed & leaky & fixed \\
\midrule
LR      & 87.1 & 87.1 & 52.4 & 52.5 & 3.9 & 3.9 & 46.8 & 47.4 \\
RF      & 96.1 & 91.2 & 82.7 & 59.2 & 98.8 & 4.2 & 38.6 & 47.3 \\
XGBoost & 96.4 & 91.8 & 85.2 & 61.3 & 99.0 & 4.3 & 44.5 & 49.2 \\
MLP     & 89.8 & 90.8 & 57.4 & 58.6 & 4.1 & 4.2 & 40.9 & 42.4 \\
IF      & 0.2 & 0.2 & 0.5 & 0.5 & 0.0 & 0.0 & 2.8 & 2.9 \\
\bottomrule
\end{tabular}
\end{table}

\begin{figure}[!htbp]
\centering
\includegraphics[width=0.86\textwidth]{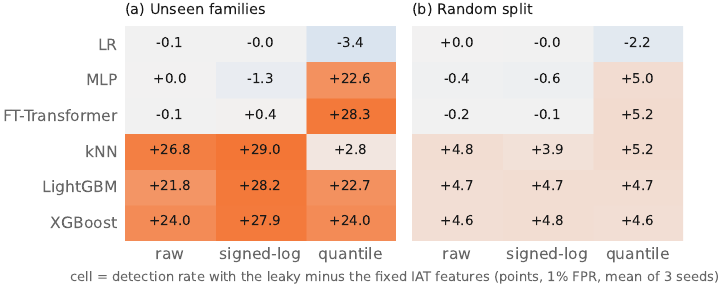}
\caption{Leaky minus fixed detection rate (points, 1\% FPR) per model and input transform (Cloud-DDoS-2024,
same splits). Trees exploit the leak under any transform; the MLP and the FT-Transformer only with quantile
inputs; $k$-NN, at this threshold, mainly without them; LR never. On the fixed data the transforms differ by at most 1.2 points.}
\label{fig:transform}
\end{figure}

\textbf{Size, and who exploits it.} Table~\ref{tab:leak} compares the two versions on identical
splits. The leak lifts XGBoost's unseen-family detection from 61.3\% to 85.2\% and its random-split
detection from 91.8\% to 96.4\%; random forest gains as much. Nearly all of the family gain comes
from one fold: the trees detect 99\% of held-out Bypass with the leak and 4\% without it. On the other
three families the two versions differ by at most 6 points, in either direction (XGBoost, leaky
vs.\ fixed: ACK/RST 88.6 vs.\ 82.6, Misc 75.0 vs.\ 79.6, SYN 78.2 vs.\ 78.4).
Logistic regression and the MLP, fed signed-log inputs, are unaffected on this testbed. Epoch values lie between $1.7025$ and $1.7030\times10^{9}$,
so after the signed-log transform they collapse to almost the same value, and a linear score cannot carve a
time interval in any case, whereas a tree can split on the raw value at any pair of timestamps. For
the neural models the input transform decides (Fig.~\ref{fig:transform}). Leakage therefore does not only
inflate numbers; it distorts the comparison between model classes: on unseen families XGBoost leads LR by 33
points with the leak and by 9 without it.

\textbf{The leak cuts both ways.} When the held-out attacks were captured \emph{after} every training
attack, the leak hurts: on the later-day holdout, leaky RF detects 38.6\% against 47.3\% fixed, and
XGBoost 44.5\% against 49.2\%. A tree that has learned ``attack time intervals'' places later
traffic outside them. The ranking changes with it: LR (46.8\%) leads both tree ensembles with the leak, and
XGBoost leads without it. On this testbed the leak thus rewards held-out attacks that fall inside the training
attack period and penalises those that do not, so leaky results depend on the capture schedule as well as on
the attacks.

\begin{figure}[!htbp]
\centering
\includegraphics[width=0.86\textwidth]{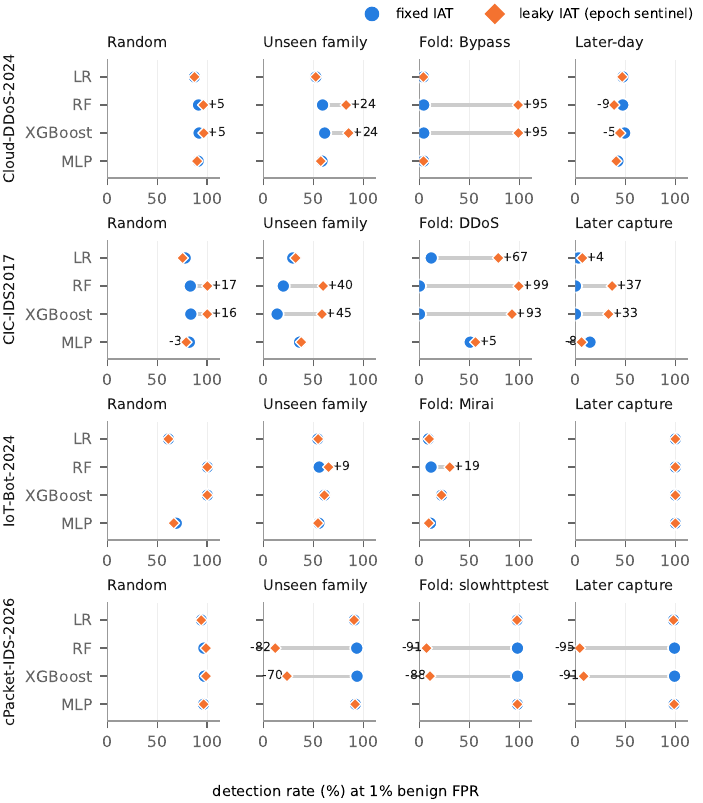}
\caption{Leaky vs.\ fixed IAT features on identical splits (Cloud-DDoS-2024, detection rate at 1\% benign FPR,
mean of three seeds); rows 2--4: the same grid on CIC-IDS2017, IoT-Bot-2024 and cPacket-IDS-2026. The third panel of each row
is the held-out family with the largest leaky--fixed gap for the trees, chosen after the runs (all folds:
Table~\ref{tab:folds}). Trees gain on held-out attacks captured inside the training-attack period and lose on
attacks captured later on Cloud-DDoS-2024 but gain on them on CIC-IDS2017. LR and MLP move little on average, but
LR does on single CIC-IDS2017 folds. On IoT-Bot-2024 (row 3), only RF on held-out Mirai gains. On cPacket-IDS-2026 (row 4) the leak makes the trees fail on unseen tools.}
\label{fig:dumbbell}
\end{figure}

\textbf{Across releases.} We repeat the
comparison on the other NTLFlowLyzer releases with the sentinel (Sec.~\ref{sec:audit}), with the same models,
threshold rule and repair (applied to all 15 IAT columns) on identical splits (Fig.~\ref{fig:dumbbell}, rows
2--4). On CIC-IDS2017 we use all 2.44\,M flows (38.5\% leaky), hold out six attack families one at a time
(DoS, DDoS, PortScan, brute force, web, botnet), and hold out the Friday attacks (botnet, PortScan, DDoS;
263k flows) as the later capture.

The leak is larger here than on Cloud-DDoS-2024. With it, both tree ensembles detect 100.0\% of attacks on a
random split, against 83.0\% (RF) and 83.5\% (XGBoost) after the fix. On unseen families they detect
59.8\% and 58.6\% with the leak and 19.9\% and 13.7\% without: the leak triples or quadruples the
zero-day score. As on Cloud-DDoS-2024, the gain sits in a few folds. Held-out DDoS goes from 0.0\% (fixed)
to 99.4\% (RF) and 92.6\% (XGBoost); PortScan goes from 0.1\% and 0.4\% to 98.4\% and 93.6\%; web attacks
from 0.0\% and 3.6\% to 42.5\% and 48.6\%. Botnet and brute force barely move. Unlike Cloud-DDoS-2024, the
later capture does not penalise the leak here. The fixed trees detect none of the Friday attacks (0.0\%),
and the leaky ones 36.6\% and 33.0\%. The sign of the effect on later attacks thus depends on the capture
schedule, as argued above, and cannot be predicted from the model.

The linear model is not immune either. LR on the held-out DDoS fold detects 78.9\% with the leak and 11.8\%
without; on PortScan the leak \emph{lowers} it from 51.1\% to 4.8\%. Its mean over families moves by only
3 points (32.2 vs.\ 29.4) because these two folds cancel. The MLP's family mean moves by 2 points (37.9 vs.\
36.2). Once the leak is fixed, it detects the most Friday attacks (14.5\%, against 3.0\% for LR and 0.0\% for
the trees).

LR does not learn the capture time, however. We retrained it on versions of the data that keep only part of the
sentinel (three seeds). Replacing every
sentinel by one constant time gives nearly the same result as the leak (DDoS 75.6\%, PortScan 4.4\%), and so does
giving each leaking flow the time of a random other one (78.0\% and 6.0\%). The two folds move for different
reasons. For PortScan, the \emph{presence} of a sentinel is enough: adding three 0/1 columns that mark one-packet
directions to the fixed data also lowers detection to 4.0\%. The fixed score is itself fragile, because the average
PortScan flow lies almost exactly on the threshold, and dropping all IAT columns lowers it to 1.8\% as well. For
DDoS, the 0/1 columns do not reproduce the gain (14.2\%); the \emph{size} of the sentinel does. Only 0.06\% of DDoS
flows carry it, so it acts through the other flows. An epoch value is so large that, after standardization, the
genuine IATs in the same column shrink to a narrow range. LR then relies less on them and more on the other features,
which place DDoS closer to the threshold. Dropping the IAT columns altogether also raises DDoS detection, to 47.1\%. In addition, the sentinel lowers the
scores of one-packet benign flows, which set the threshold: the leaky model detects only 0.7\% of DDoS when we give it
repaired features. For LR, the leak is thus a change of input scale that moves two borderline families across the
threshold, not a time signal.

On IoT-Bot-2024 (5\% sample: 1.23\,M benign, Mirai capped at 1\,M flows, all 179k Gafgyt; 74.5\% leaky,
26 IAT columns repaired) the leak matters little, mostly because the trees solve most of the task without it: RF and XGBoost
detect 100.0\% of attacks on a random split with and without the leak, and every model, LR included,
detects 100.0\% of held-out Gafgyt either way. Only held-out Mirai leaves room, and there only RF gains
(30.3\% leaky vs.\ 11.6\% fixed; $\pm$14 points across seeds), while XGBoost (22.0 vs.\ 22.2), LR and the
MLP do not move. A leak inflates results only where the features alone do not already solve the task;
a 75\% leak rate says little about its effect. The later capture tells the same story: with March 2019
Mirai held out (222k flows; December--February Mirai known, Gafgyt left out), every model detects
100.0\% with and without the leak.

cPacket-IDS-2026 shows the opposite sign. We use every attack flow (51k) and 2\,M benign flows, hold out one
attack tool at a time (hping3, slowhttptest, Slowloris types 2--4, MHDDoS; wrk has 60 flows and stays known),
and hold out the attacks after 30 Sep 2025 (12.8k Slowloris and slowhttptest flows) as the later capture;
68\% of flows and 95\% of attack flows carry the sentinel. On a random split the leak adds about 2 points
to the trees (98.6 vs.\ 96.6 for RF). On unseen tools it \emph{destroys} them: RF detects 11.8\% with the
leak and 93.4\% without, XGBoost 23.6\% and 93.7\%. Held-out slowhttptest drops from 98.1\% to 7.0\% (RF),
held-out hping3 from 80.2\% to 0.1\%, and the later capture from 99.1\% to 4.3\%. Only held-out MHDDoS depends on the
seed: leaky RF detects 7\% of it in two seeds and 97\% in the third (Table~\ref{tab:folds}). LR and the MLP stay
within one point (LR 90.7 vs.\ 90.9, MLP 91.8 vs.\ 92.0 on unseen tools). Each tool ran in its own window,
and almost every attack flow carries its time, so a leaky tree learns the training attacks' windows and
scores flows from any other window as benign. Here the leak would lead a reader to discard tree ensembles
for zero-day detection, whereas without it they are the best models.

Taken together, the same bug inflates unseen-attack results on two releases (Cloud-DDoS-2024, CIC-IDS2017),
deflates them on a third (cPacket-IDS-2026) and on the fourth (IoT-Bot-2024) moves only RF. Its effect
depends on the capture schedule and on how easy the task is without it, so a leaky result cannot be
corrected after the fact. It has to be rerun on fixed features.

\textbf{How much leak is enough.} To separate the leak's size from its pattern we write it into the
fixed data on purpose: for a share $p$ of all flows, the 18 sentinel columns receive the flow's own capture
time, as the extractor does for single-packet directions. The flows are drawn uniformly at random, regardless
of label, and the draws are nested, so the flows injected at $p=5\%$ are among those at $p=20\%$. As a
check we also replay the released values on the flows that carry them in the release. Two anchors validate
the setup: on unseen families, $p=0$ reproduces the fixed results of Table~\ref{tab:leak} within 0.2 points and
the replay at $p=69\%$ the leaky ones within 0.5 points, for every model.

\begin{figure}[!htbp]
\centering
\includegraphics[width=0.86\textwidth]{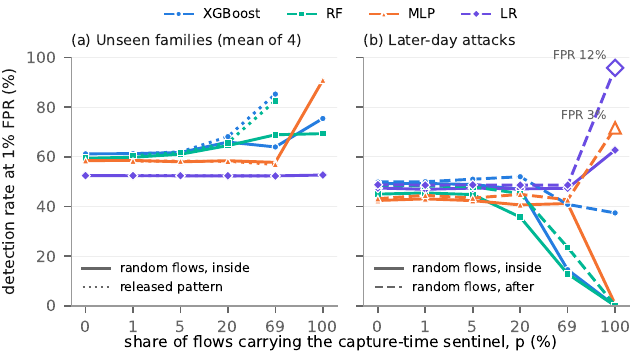}
\caption{Controlled injection (Cloud-DDoS-2024, fixed data). The capture-time sentinel is written into a
share $p$ of all flows, drawn at random regardless of label (solid), or the released values on the flows
that carry them (dotted, at most 69\%). (a) Mean over the four held-out families. (b) Later-day holdout with
the usual training set (inside) and with training cut before the held-out attacks (after, dashed). Hollow
markers: the 1\% threshold flags more than 2\% of test benign flows (label = realized FPR). Isolation Forest
stays below 3.2\% throughout (not shown). Means of three seeds.}
\label{fig:inject}
\end{figure}

Figure~\ref{fig:inject}(a) shows that the trees respond gradually. Their unseen-family score barely moves
at 1\% and 5\%: XGBoost goes from 61.2\% to 61.7\%, and random forest's held-out Bypass rate from 4.2\% to 9.1\%.
By $p=20\%$ the leak is clearly visible: XGBoost reaches 65.9\% and RF 64.5\%, and both detect 23\% of Bypass.
The released pattern is worse than random flows of the same number. At $p=69\%$ the replay gives XGBoost
85.3\%, against 64.0\% for random flows (the latter unstable across seeds: Bypass 4\%, 70\% and 4\%). The
reason is where the release puts the sentinel: on 96\% of the Bypass flows, but on only 24\% of the training
attacks and 55\% of the training benign flows. Random injection also costs the trees on other families
(at $p=100\%$, RF on SYN drops from 76.5\% to 49.7\%), so in the mean these losses offset part of the Bypass
gain. On a random split the same injection lifts XGBoost from 91.7\% to 94.8\% at $p=69\%$ and 96.8\% at
$p=100\%$. LR does not move on either split. The MLP ignores the sentinel up to $p=69\%$ but jumps to 90.9\% (Bypass 99.5\%) at
$p=100\%$. Once every value in the column is a timestamp, standardization spreads the capture over the whole
feature range, whereas a mixture with genuine near-zero IATs squeezes it into a sliver. This is the
transform effect of Fig.~\ref{fig:transform}, seen from the data side.

Schedule overlap decides the sign (Fig.~\ref{fig:inject}(b)). On the later-day fold, benign training flows
were captured during the held-out attack hours. Any model that learns time therefore labels those hours
benign: at $p=69\%$ XGBoost falls from 49.2\% to 14.6\%, and at $p=100\%$ RF, XGBoost and the MLP detect
$\le$0.7\%. If we instead cut training before the first day-2 attack, so that the held-out attacks lie
\emph{after} everything seen, the trees still lose (RF 48.6\%$\to$0.2\%, XGBoost 49.9\%$\to$37.4\% at
$p=100\%$). LR and the MLP appear to gain (95.8\% and 71.6\%), but only by flagging everything late. Their
1\% threshold, set on earlier validation flows, flags 12\% and 3\% of the test benign flows. A leak thus does
not add a fixed bonus: whether it raises or lowers a score depends on when the held-out attack was captured
relative to the training data.

\textbf{Which models exploit it.} We add LightGBM, $k$-NN ($k=15$, distance-weighted) and an
FT-Transformer~\cite{gorishniy2021revisiting}, and feed every model three input versions: raw values,
signed-log and a per-feature quantile transform to a normal distribution. The scale-sensitive models
standardize afterwards. Figure~\ref{fig:transform} gives the leaky$-$fixed gap. The trees exploit the leak
under every transform (+22 to +28 points on unseen families). The MLP and the FT-Transformer exploit it
\emph{only} with quantile inputs: +22.6 and +28.3 points, with held-out Bypass going from 4\% to 68\% and 99\%.
The MLP does so in two of three seeds (99\% of Bypass each) and misses the leak in the third (4\%).
With raw or signed-log inputs they stay within 1.3 points. A rank transform keeps the order of the
timestamps at full resolution, while raw standardization and signed-log compress the six-day capture into
about $10^{-4}$ of the feature range. LR does not exploit the leak with any input: a monotone score cannot
pick out the attack windows. $k$-NN appears to do the opposite of the smooth models: it gains with raw and signed-log
inputs (+26.8, +29.0) but hardly with quantile inputs (+2.8).

The difference comes from one fold and one operating point. On the other three families $k$-NN gains 2.5 to 8 points under
every transform. On held-out Bypass it goes from 4\% to 99\% with raw and signed-log inputs and stays at 4\% with
quantile inputs, yet there too the leak raises its AUROC, from 0.90 to 0.98. So $k$-NN uses the leak under every
transform, and what differs is whether the Bypass flows clear the 1\% threshold. Unlike LR, it uses the time itself: with a
constant sentinel, or with 0/1 columns instead, its results equal the fixed ones (Bypass 4.0\%).

The scores show how. Without the leak, a Bypass flow is practically identical to its 15 nearest training flows
(median distance below $10^{-6}$), which are a mix of attack and benign flows, so its score is the share of attacks among them
(0.18 to 0.57 across seeds, against a threshold of 0.60 to 0.67). With raw or signed-log inputs, the leak leaves these
neighbours almost unchanged (34\% attacks either way), but their times now differ slightly. Distance weighting then gives nearly
all the weight to the neighbours closest in capture time, which are attacks, and the score rises to 0.86 to 1.00.
Even shuffled times, which carry no information, lift Bypass detection to 28\% ($\pm$11) with raw inputs, because they too
break the ties. With quantile inputs, time spreads over the whole range and makes up about 75\% of the squared distance. The
neighbours are then at similar distances and share the vote (Bypass scores of 0.38 to 0.77), while the threshold
rises to 0.76 to 0.79. It is set by benign flows captured during the attacks: 93\% of the benign validation flows at or
above it lie within 5\,min of a training attack, against 16\% of all benign ones. At 5\% false positives, the same model
detects 99\% of Bypass, against 68\% without the leak.

On clean data the transform costs at most 1.2 points for any model, so the choice of transform is otherwise arbitrary,
yet it decides whether the neural models learn the leak and whether $k$-NN's use of it shows at the reported
threshold. Their robustness is therefore not
a property of the model class: an MLP or a transformer is safe only under some preprocessing choices.

\textbf{Where it lives.} The 30 IAT features (18 of which carry timestamps) on their own detect 91.3\%
of attacks on a random split when leaky and 33.3\% when fixed (XGBoost, 1\% FPR; AUROC 0.996 vs.\
0.872): capture time alone nearly solves the random split. They do not detect held-out Bypass on
their own (3.9\% either way); the leak acts through their interaction with the other features.
Conversely, XGBoost without any IAT feature matches the full fixed model exactly (61.3\% on unseen
families, 91.8\% random), and its leaky and fixed versions are identical, which confirms that the
leak is confined to these columns and that dropping them costs nothing.

\section{Schedule Confounding Survives the Fix}
\label{sec:confound}

Removing the sentinel does not remove time. Five of the six releases record their attacks in separate windows or
sessions while benign traffic runs through most of the capture (in NF-UNSW-NB15-v3 all attack classes run through both
sessions), so anything that makes benign traffic
inside the windows look different, such as a different service mix, side effects of the attack, or
scheduled jobs, lets a detector learn \emph{when} instead of \emph{what}. We measure this on all six
releases, on the fixed features (epoch values set to 0 where a release leaks), with three checks on
the same 5\% samples as the audit (for cPacket-IDS-2026, every attack flow and 5\% of benign), with
at most 200,000 flows per classifier and three seeds.

\paragraph{Windows.} An attack window is a run of 5-minute bins holding at least two sampled attack
flows, with gaps of at most one bin merged. The share of benign flows inside the windows ranges from
17\% (Cloud-DDoS-2024) and 25\% (CSE-CIC-IDS2018) to 46\% (cPacket-IDS-2026), 58\% (NF-UNSW-NB15-v3)
and 84\% (IoT-Bot-2024).

\begin{figure}[!htbp]
\centering
\includegraphics[width=0.86\textwidth]{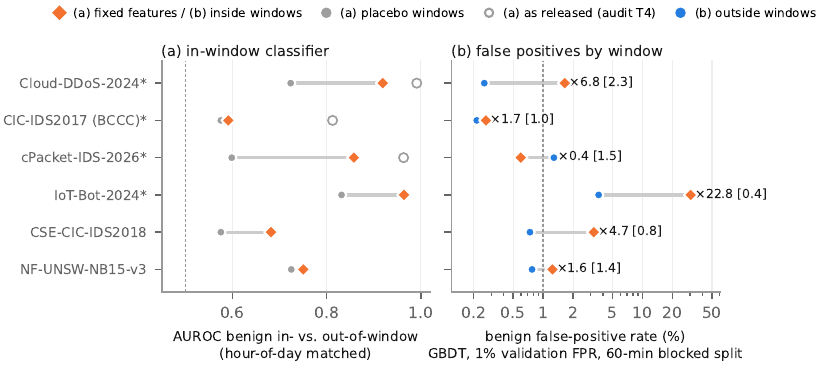}
\caption{Schedule confounding after the fix (* = release that carried the sentinel; its epoch values
are set to 0). (a)~AUROC of separating benign flows inside vs.\ outside the attack windows,
hour-of-day matched, against placebo windows at attack-free times and the as-released value (hidden
behind the diamond where equal). (b)~Benign false-positive rate outside vs.\ inside the attack windows
at a 1\% validation FPR (gradient boosting, 60-minute time-blocked split); ratio, and in brackets the
ratio of a benign-only Isolation Forest. IoT-Bot-2024: 84\% of benign flows lie in one window, so its
ratio reflects one capture session.}
\label{fig:confound}
\end{figure}

\paragraph{Is benign traffic inside the windows different?} A gradient-boosted classifier separates
benign flows inside the windows from benign flows outside them (Fig.~\ref{fig:confound}a). Matching
the number of flows per hour of day removes the time-of-day effect. Moving the same windows to random
attack-free times (\emph{placebo}) gives what ordinary drift of benign traffic produces. The difference
between the two is the part specific to the attack windows. It is large in cPacket-IDS-2026 (0.86 vs.\
0.60 placebo) and Cloud-DDoS-2024 (0.92 vs.\ 0.72), moderate in IoT-Bot-2024 (0.96 vs.\ 0.83) and
CSE-CIC-IDS2018 (0.68 vs.\ 0.58), and absent in BCCC-CIC-IDS2017 (0.59 vs.\ 0.58) and NF-UNSW-NB15-v3
(0.75 vs.\ 0.72). The strongest single features point to attack side effects on benign traffic: forward
RST counts in cPacket-IDS-2026 (AUROC 0.68), ACK counts and header-byte statistics in Cloud-DDoS-2024
(0.74), forward packet lengths in CSE-CIC-IDS2018 (0.64). BCCC-CIC-IDS2017 shows why the fix comes
first. With its released features, in-window benign is separated at 0.81, the T4 value of the audit,
but so are the placebo windows (0.81): the sentinel encodes time everywhere, and once it is removed
nothing specific to the windows is left.

\paragraph{Do detectors notice?} We set the threshold at a 1\% FPR on benign validation flows and use
a 60-minute time-blocked split, so the test windows were never seen in training
(Fig.~\ref{fig:confound}b). In Cloud-DDoS-2024, gradient boosting flags in-window benign flows 6.8
times as often as outside ones (1.65\% vs.\ 0.26\%, 95\% CI 3.7--13.3), and the benign-only Isolation
Forest, which never sees an attack label, 2.3 times as often (1.4--3.5). There the in-window traffic is
unusual in itself. cPacket-IDS-2026 (Isolation Forest 1.5, CI 1.35--1.77) and NF-UNSW-NB15-v3 (1.4,
1.17--1.68) show the same, weaker. In CSE-CIC-IDS2018 only the supervised detector reacts (4.7, CI
4.0--5.6, against 0.76 for the Isolation Forest): in-window benign flows look like the attacks rather
than unusual, which fits attack flows labelled benign, as documented for its predecessor CIC-IDS2017~\cite{engelen2021troubleshooting}. In
BCCC-CIC-IDS2017 neither ratio differs from 1. In cPacket-IDS-2026 the supervised detector flags
in-window benign flows \emph{less} often (0.45).

\paragraph{Counterfactual retraining.} We retrain the detector with the same attacks but benign
training flows drawn only inside the windows, only outside them, or at random (equal counts, shared
test set). In Cloud-DDoS-2024, the detector trained on outside-only benign flags 3.1\% of in-window
benign test flows, against 0.14\% when trained on inside-only benign (blocked split; 3.2\% vs.\ 0.19\%
on a random split). Its AUROC on unseen windows falls from 0.92 to 0.62. In BCCC-CIC-IDS2017,
cPacket-IDS-2026 and NF-UNSW-NB15-v3 the three arms agree (TPR within 0.01 on the random split; on
the blocked split BCCC-CIC-IDS2017 varies by 0.08, within its seed spread). In CSE-CIC-IDS2018 every
arm flags 13--21\% of in-window benign flows on the blocked split, consistent with mislabelled flows
rather than a learned confound.

\paragraph{IoT-Bot-2024: the confound is the capture session.} IoT-Bot-2024 merges captures recorded
at different times. 84\% of its sampled benign flows fall into a single 65-minute window on
10~January 2019, which also holds 57\% of the sampled Mirai flows. Here the in-window classifier mostly
tells this capture from the others, and the placebo varies widely (0.68--0.98). Trained with benign
flows from outside the windows only, gradient boosting cannot tell Mirai flows from the benign flows of
that hour (AUROC 0.52, TPR 0.08 at 1\% FPR, random split). Trained with benign from inside the windows,
it separates them perfectly. On the blocked split, where that hour lands entirely in either training or
test, the detector flags 31\% of in-window benign flows against 3.6\% outside (\(\times\)22.8), while
the Isolation Forest does not (0.42). What the detector learns is which capture a flow came from, and
its reported accuracy holds only when benign and attack flows come from the same capture.

\paragraph{Cloud-DDoS-2024 in detail.} Inside the windows, system traffic makes up 29.8\% of benign
flows (8.2\% outside) and web browsing 27.6\% (9.5\%). Every model of Table~\ref{tab:main} flags in-window
benign flows 2.2--2.7 times as often as outside them (XGBoost, family folds: 2.1\% vs.\ 0.8\%), and
false positives also concentrate by service: at a 1\% overall FPR, XGBoost flags 4.2\% of web, 3.5\% of
FTP and 2.8\% of SSH flows.

\paragraph{Summary and recommendation.} After the fix, benign traffic recorded during attacks is
distinguishable in four of six releases, a detector exploits it in two (Cloud-DDoS-2024 and
IoT-Bot-2024), and in a third the pattern points to label noise. The confound is a property of how
each release was recorded, so it has to be measured per dataset. Report the false-positive rate inside
and outside the attack windows and per service next to the global FPR, evaluate on time-blocked
splits, and state which capture sessions benign and attack flows come from. A ratio well above 1 for a
benign-only detector is a property of the dataset, not of the model.

\section{Root Cause: Re-Extracting Flows from Packets}
\label{sec:rootcause}

Section~\ref{sec:taxonomy} traced the sentinel to one helper in NTLFlowLyzer. Concurrent work by
Pietik{\"a}inen~\cite{pietikainen2026flowlint} found the same fault in the BCCC-CIC-IDS2017 and BCCC-CSE-CIC-IDS2018
tables, located it in NTLFlowLyzer's source (the function that computes the gaps returns the timestamps themselves
when there is no gap), and reports the local-time offset and other defects (final ACKs split into separate flows,
timeouts read in the wrong unit). It also re-extracted CIC-IDS2017 with NLFlowLyzer-V1.0 and its shipped settings,
reproducing all but three of the released TCP rows and, in an exploratory run with the UDP test re-enabled, the
UDP rows. It
does not patch the IAT fault. We add two tests of the cause: a prediction checked on four releases, three of which
flowlint does not examine, and a controlled re-extraction in which the patch is the only change.

\textbf{The rule.} If the helper is the cause, the leak is deterministic: the all-packet IAT statistics hold an
epoch value exactly when a flow has one packet, the forward ones exactly when the forward direction has one
packet, and the backward ones likewise. Mean, minimum, maximum, median, mode and total then equal that packet's
capture time, and the standard deviation, variance, skewness and coefficient of variation are 0 (the spread of
one value). The released CSVs contain the packet counts, so the rule can be checked without packets. In the
audit samples of all four BCCC releases (13.5 million flows) the rule holds both ways: no flow
whose directions all have more than one packet carries an epoch value, and every flow with a one-packet direction
does, except 184 flows (0.003\%) of IoT-Bot-2024 (Table~\ref{tab:rootcause}, top). All 184
exceptions go one way: a one-packet direction whose IAT holds no epoch value in range. We have not found their cause. The share of flows with an epoch
value equals the share with a one-packet direction in every release, and the affected statistics are exactly
the predicted ones (mean, minimum, maximum and total; median and mode where the release has them). The rule
also holds for cPacket-IDS-2026, whose BCCC page names a ``NetFlowLyzer'', so that release was built with
NTLFlowLyzer's IAT code under whatever name.
It also explains why the leak rate differs by
class: it follows the share of one-packet directions, which is set by how a tool or service talks. In
BCCC-CIC-IDS2017 99.9\% of port-scan flows leak against 35\% of benign ones, and in cPacket-IDS-2026 all
hping3 SYN-flood flows against 68\% of benign ones; in Cloud-DDoS-2024 benign flows leak slightly more often
than attack flows (70\% vs.\ 67\%). The leak therefore does not mark attacks as such; it marks time, which the
schedule ties to the label (Section~\ref{sec:taxonomy}).

\textbf{The patch.} We changed the helper to return an empty list when it receives fewer than two packets, so
the IAT features fall back to 0, the value each feature already returns for an empty list and the value
CICFlowMeter writes (a five-line change; artifact). Nothing else differs between the two builds.

\textbf{Re-extraction.} We ran NLFlowLyzer-V1.0 (commit \texttt{c5406e1}, Nov.\ 2023), the version that
reproduces the TCP rows of BCCC-CIC-IDS2017~\cite{pietikainen2026flowlint}, with its shipped settings, once as
released and once patched, on the CIC-IDS2017 packet captures~\cite{sharafaldin2018cicids}: first on the first
1\,GB of the Friday capture, then on the whole Friday capture (8.8\,GB; 2--3\,h and
18\,GB of memory per build). Our copy of the Friday file matches the MD5 checksum published by the dataset's authors. V1.0 as released extracts only TCP: its UDP test is commented out (and names a class
that does not exist), although the release also has UDP flows. As in~\cite{pietikainen2026flowlint}, we therefore
also ran builds with that test re-enabled, again as released and patched; they leave the TCP handling unchanged.

\emph{The stock builds reproduce the release}, confirming~\cite{pietikainen2026flowlint} on our setup. We matched our flows to the released ones by 5-tuple and start
time, leaving out flows that start in the last 300\,s of a capture (V1.0's idle timeout), whose ends the cut can
change. On the whole Friday, the UDP-enabled stock build reproduces the release: every one of the 623,186
released flows before that edge matches one of ours, with equal packet counts and equal values in all 15 IAT
columns. Our output has 26 flows (0.004\%) that the release does not. The TCP-only build matches every released
TCP flow and has 33 flows of its own (0.007\%); the two builds differ by seven lone-ACK flows, whose cause we have not
traced. On the 1\,GB slice, packet
counts and IAT values agreed in only 99.0\% of matched UDP flows; on the whole day the agreement is complete,
consistent with the slice cutting long UDP exchanges short.

\emph{The patch removes the sentinel and nothing else.} The stock output carries an epoch value in 57.7\% of the
450,811 TCP flows of Friday and in 47.1\% of all 626,692 flows with UDP, every value on the diagonal of
Fig.~\ref{fig:problem} with the release's 4\,h offset, and the one-packet rule holds for every flow in every
column group, with exactly the six predicted statistics affected. The patched output, with the same flows and the
same share of one-packet directions, holds no epoch value in any feature (Table~\ref{tab:rootcause}, bottom). The
helper does not depend on the protocol, so this holds for UDP flows as well: the helper is the whole cause.

\emph{Who leaks.} The matched flows inherit the release labels, and the leak rate per label is identical in our
stock output and in the release. Over all Friday flows, TCP and UDP, 99.9\% of PortScan flows leak, 84.0\% of
Botnet (Ares), 35.4\% of benign flows and 0.1\% of DDoS (LOIC) flows; over TCP flows only, the benign rate is
50.1\% and the attack rates are unchanged. The rate follows how each tool talks, not whether it attacks: a scan probe or its reset
is a one-packet direction, while LOIC's HTTP flood mostly yields flows with several packets each way.

\textbf{Where the one-packet flows come from.} In the stock output 12.9\% of all Friday flows (17.9\% of TCP flows; 41\% on the slice)
hold a single packet: 70\% of them a lone ACK, 26\% a lone RST, 2\% a lone FIN, 1\% a lone SYN and 0.4\% a lone UDP
datagram, with the same counts within 0.02\% in the release.
NLFlowLyzer closes a TCP flow when the packet after the second FIN or after a RST arrives, and opens a new flow
with that packet, so the final ACK of a normal teardown becomes a flow of its own~\cite{pietikainen2026flowlint}.
Each such split-off ACK and each lone RST is a one-packet flow and therefore carries the sentinel. The two defects compound: the
flow-splitting fault manufactures one-packet flows, and the IAT fault turns each into a timestamp.

\begin{table}[!htbp]
\caption{Root cause. Top: share of flows with an epoch value in an IAT feature, and agreement with the
one-packet rule, in the 5\% audit samples of the released data. Bottom: the same for our re-extraction of the CIC-IDS2017 Friday capture (first 1\,GB: 5,308 TCP flows, 11,191 with UDP; whole day:
450,811 TCP flows, 626,692 with UDP) with NLFlowLyzer-V1.0 as released and with the patch; +UDP: V1.0 with its UDP test re-enabled.}
\label{tab:rootcause}
\centering\footnotesize\setlength{\tabcolsep}{2.4pt}
\begin{tabular}{llrrr}
\toprule
Data & Build & Epoch IAT & 1-packet dir. & Agreement \\
\midrule
Cloud-DDoS-2024$^a$ & BCCC release & 65.4\% & 65.4\% & 100\% \\
BCCC-CIC-IDS2017  & BCCC release & 38.5\% & 38.5\% & 100\% \\
cPacket-IDS-2026  & BCCC release & 67.8\% & 67.8\% & 100\% \\
IoT-Bot-2024      & BCCC release & 74.5\% & 74.5\% & 99.997\% \\
\midrule
CIC-IDS2017, Fri.\ 1\,GB & stock   & 44.6\% & 44.6\% & 100\% \\
CIC-IDS2017, Fri.\ 1\,GB & patched & 0\%    & 44.6\% & -- \\
CIC-IDS2017, Fri.\ 1\,GB, +UDP & stock   & 34.1\% & 34.1\% & 100\% \\
CIC-IDS2017, Fri.\ 1\,GB, +UDP & patched & 0\%    & 34.1\% & -- \\
CIC-IDS2017, Friday      & stock   & 57.7\% & 57.7\% & 100\% \\
CIC-IDS2017, Friday      & patched & 0\%    & 57.7\% & -- \\
CIC-IDS2017, Friday, +UDP & stock   & 47.1\% & 47.1\% & 100\% \\
CIC-IDS2017, Friday, +UDP & patched & 0\%    & 47.1\% & -- \\
\bottomrule
\end{tabular}

\smallskip\footnotesize $^a$ Including the flows labelled \emph{suspicious}, which the audit drops (69\% without them).
\end{table}

\textbf{The clock offset.} The same run explains the offset of Section~\ref{sec:audit}. The leaked value is the
raw packet time, which is UTC, but the tool writes the \texttt{timestamp} column with Python's
\texttt{datetime.fromtimestamp}, which converts to the time zone of the machine that runs the extraction and
stores no zone. Run with the Toronto zone, our stock build gives the same 4\,h (summer) offset as the release, in line with
\cite{pietikainen2026flowlint}, who place the extraction in Eastern and the capture in Atlantic time.
So the timestamp column of these releases depends on where they were extracted, a second, smaller defect that
matters to anyone who aligns flows with attack schedules published in another zone.

We have reported the fault to the maintainers (Section~\ref{sec:checklist}).

\section{Leak-Free Unseen-Attack Baselines}
\label{sec:baseline}

\begin{table}[!htbp]
\centering
\caption{Leak-free detection rate (\%) at 1\% benign FPR, mean of three seeds. Random: random split.
Family: mean $\mathrm{TPR}_u$ over the four held-out families (95\% bootstrap CI), with the Bypass
fold and the mean without it. Scen.: mean over 17 single-scenario folds. Later: five second-day
scenarios held out together.}
\label{tab:main}
\footnotesize
\setlength{\tabcolsep}{2.6pt}
\begin{tabular}{@{}l c c c c c c@{}}
\toprule
Model & Random & Family [95\% CI] & Bypass & excl.\,Byp. & Scen. & Later \\
\midrule
LR       & 87.1 & 52.5 [52.0, 53.0] & 3.9 & 68.7 & 55.6 & 47.4 \\
RF       & 91.2 & 59.2 [58.9, 59.6] & 4.2 & 77.6 & 63.0 & 47.3 \\
XGBoost  & \textbf{91.8} & \textbf{61.3} [61.0, 61.6] & \textbf{4.3} & \textbf{80.2} & \textbf{65.5} & \textbf{49.2} \\
MLP      & 90.8 & 58.6 [58.3, 59.0] & 4.2 & 76.8 & 61.8 & 42.4 \\
IF       & 0.2 & 0.5 [0.5, 0.5] & 0.0 & 0.7 & 1.4 & 2.9 \\
\bottomrule
\end{tabular}
\end{table}

\textbf{Unseen families cost 30 points.} With the leak removed (Table~\ref{tab:main}), holding out a
family drops the best model, XGBoost, from 91.8\% to 61.3\%; it leads the other supervised models by
2--9 points (paired bootstrap). A compact set of 41 interpretable features keeps most of this
(60.4\%), so the gap is not an artefact of the 313-feature representation. Single-scenario holdout
is not easier (65.5\%): twelve scenarios are detected at 76--88\%, but four second-day scenarios stay
hard even with their siblings in training (Flag-OSYN 22\%, OSYNP 26\%, SYN-TIME 21\%, RST-ACK 59\%).
The benign-only Isolation Forest ranks attacks above benign traffic (AUROC about 0.75) yet detects
under 1\% at 1\% FPR. At 0.1\% FPR the trees keep 55--57\% while LR falls to 18.6\%, and MLP results
vary by up to 34 points across seeds, so single-seed comparisons at strict operating points mislead.

\begin{table}[!htbp]
\centering
\caption{Label-free remedies under family holdout: $\mathrm{TPR}_u$ (\%) at 1\% benign FPR,
mean of three seeds. Thresholds on half of the benign validation flows.}
\label{tab:remedies}
\footnotesize
\setlength{\tabcolsep}{3.5pt}
\begin{tabular}{@{}l ccccc@{}}
\toprule
Detector & SYN & ACK/RST & Bypass & Misc & Mean \\
\midrule
XGBoost                & \textbf{78.5} & \textbf{82.5} & \textbf{4.3} & \textbf{79.5} & \textbf{61.2} \\
Benign envelope        & 0.8 & 1.3 & 0.0 & 1.6 & 0.9 \\
IF, header features    & 0.3 & 0.2 & 0.0 & 0.2 & 0.2 \\
XGBoost + envelope     & 74.5 & 78.6 & 4.0 & 75.2 & 58.1 \\
XGBoost + IF (header)  & 74.3 & 78.6 & 4.0 & 74.6 & 57.9 \\
\bottomrule
\end{tabular}
\end{table}

\begin{table}[!htbp]
\centering
\caption{Leak-free detection rate (\%) at 1\% benign FPR on the other three BCCC releases (fixed features, mean of three
seeds). Family: mean over held-out families (six, two and four). Later: attacks captured after the training
attacks.}
\label{tab:otherbase}
\footnotesize
\setlength{\tabcolsep}{3pt}
\begin{tabular}{@{}l ccc ccc ccc@{}}
\toprule
& \multicolumn{3}{c}{BCCC-CIC-IDS2017} & \multicolumn{3}{c}{IoT-Bot-2024} & \multicolumn{3}{c}{cPacket-IDS-2026} \\
\cmidrule(lr){2-4}\cmidrule(lr){5-7}\cmidrule(lr){8-10}
Model & Random & Family & Later & Random & Family & Later & Random & Family & Later \\
\midrule
LR      & 77.8 & 29.4 & 3.0  & 61.1  & 54.4 & 100.0 & 94.0 & 90.9 & 98.2 \\
RF      & 83.0 & 19.9 & 0.0  & \textbf{100.0} & 55.8 & 100.0 & 96.6 & 93.4 & 99.1 \\
XGBoost & \textbf{83.5} & 13.7 & 0.0 & \textbf{100.0} & \textbf{61.1} & 100.0 & \textbf{97.0} & \textbf{93.7} & \textbf{99.2} \\
MLP     & 82.0 & \textbf{36.2} & \textbf{14.5} & 68.9 & 55.5 & 100.0 & 96.2 & 92.0 & 98.7 \\
\bottomrule
\end{tabular}
\end{table}

\textbf{Other releases.} Without the leak the three other releases differ widely (Table~\ref{tab:otherbase}).
BCCC-CIC-IDS2017 is the hardest: on unseen families the MLP leads with 36.2\% and the trees fall to 14--20\%, although
they are best on a random split. On cPacket-IDS-2026 unseen tools cost only 3--4 points, which suggests that its tools resemble one
another at the flow level. IoT-Bot-2024 splits by family: every model detects 100\% of held-out Gafgyt and at most
22\% of held-out Mirai. No single release is therefore a reliable stand-in for unseen attacks, and no model is best on
all of them.

\textbf{Bypass: separable, yet missed.} The largest family is the one the leak hid completely: leaky
trees detect 99\% of it, every leak-free model about 4\%. Held out, Bypass is the easiest family to
separate from benign traffic (ten features reach AUROC $\ge$0.95; best, maximum header bytes, 0.97),
but those features barely separate the \emph{known} attacks from benign traffic in training (0.68), so
no model learns to use them; XGBoost scores nearly every Bypass flow 0.49, just under the threshold.
Label-free add-ons do not recover it: a benign envelope, an Isolation Forest on 57 header features,
and their fusion with XGBoost all detect 0--4\% of Bypass (Table~\ref{tab:remedies}), and fusion costs XGBoost 3--5 points on
the other families. Bypass differs from \emph{typical} benign traffic but not from the benign
\emph{tail}, which any outlier score flags first at a 1\% FPR.

\section{Related Work}
\label{sec:related}

\textbf{Artefacts and leakage.} Arp et al.\ list data snooping, including temporal snooping, and spurious
correlations among the most common pitfalls of ML in security~\cite{arp2022dos}; TESSERACT shows that
ignoring time inflates malware detection~\cite{pendlebury2019tesseract}; and leakage is a cause of
irreproducible results across ML-based science~\cite{kapoor2023leakage}. For flow datasets, errors in
CICFlowMeter's flow construction and labelling changed conclusions on
CIC-IDS2017~\cite{engelen2021troubleshooting}; Lanvin et al.\ add misordered and duplicated packets and wrongly
labelled attacks, and measure how correcting them changes supervised detection~\cite{lanvin2023errors}; many datasets can be solved with trivial
features~\cite{flood2024badsmells}, and pre-trained traffic models rely on shared IP
identities~\cite{yu2026shortcut}. Jacobs et al.\ extract decision trees from published models and find such shortcuts,
among them TTL values that identify the testbed's hosts in CIC-IDS2017~\cite{jacobs2022emperor}. These shortcuts say
\emph{who} or \emph{where}; ours says \emph{when}. Concurrently with our work, flowlint~\cite{pietikainen2026flowlint}
infers extractor faults from released feature tables. It reports, and locates in the source code, that
NTLFlowLyzer writes capture time into the IAT statistics of one-packet flows in BCCC-CIC-IDS2017 and
BCCC-CSE-CIC-IDS2018, and re-extracts CIC-IDS2017 without patching this fault. We cover three releases it does
not examine, measure what the leak does to detectors, and confirm the cause by patching only this fault.

\textbf{Unseen-attack evaluation.} Holding out whole attack classes reveals classes that are almost never
detected~\cite{sarhan2023zeroshot,zaro2026adversarial}, and transfer across datasets can fall to
chance~\cite{cantone2024crossdataset}.

\textbf{Published results on NTLFlowLyzer releases.} We searched for every paper reporting results on an
NTLFlowLyzer-built release, or running the meter on its own captures, and read each on its publisher or
arXiv page (Table~\ref{tab:litaudit}; full list in the artefact). Of the 25 with detection experiments, none reports dropping the IAT
columns or splitting by time. Six keep them explicitly, some keep all columns~\cite{dilworth2024pu,sharma2025gnn},
one finds IAT statistics to be its top-ranked features~\cite{sathaporn2025cnnrnn}, and every stated split is random or cross-validated
(e.g.~\cite{sharma2025gnn,gutierrez2025llmflow,rizvi2026lensguard}). Headline accuracy is 87--99.99\%, and some papers
claim zero-day or unknown-attack detection without holding out an attack~\cite{govindarajan2026securerisknet,rizvi2026lensguard}.
Seven papers combine a leaky release, kept IAT columns and a random split; for eleven, the readable text
does not say. The setup closest to ours, with identifiers removed, reports 87.4\% on
Cloud-DDoS-2024~\cite{shaik2026leakagesafe}. We cannot attribute any of these numbers to the leak without the
authors' code; we report how many could contain it. The only temporal protocol we found is the
temporal holdout defined for cPacket-IDS-2026~\cite{bccc2026cpacketids}, for which no results are published yet.

\begin{table}[!htbp]
\centering
\caption{Published work on NTLFlowLyzer-built releases. Leak: share of flows whose IAT columns hold
their own capture time (Sec.~\ref{sec:audit}; $^\dagger$from~\cite{pietikainen2026flowlint}). Split: papers
stating a random or cross-validated split / a time-based split / not stated. Risk: reported numbers that can
include the leak (IAT kept or top-ranked and a random split) / probably not / cannot tell.}
\label{tab:litaudit}
\footnotesize
\setlength{\tabcolsep}{2.4pt}
\begin{tabular}{@{}lrrcccc@{}}
\toprule
Release & Leak & Papers & IAT dropped & Split & Headline & Risk \\
\midrule
Cloud-DDoS-2024      & 69\%   & 14 & 0 & 5/0/9 & 87--99\%   & 5/2/7 \\
BCCC-CIC-IDS2017     & 38.5\% & 5  & 0 & 2/0/1 & 97--99.9\% & 2/0/1 \\
BCCC-CSE-CIC-IDS2018 & 22--38\%$^\dagger$ & 2 & 0 & 1/0/0 & 93.5\% & 0/1/0 \\
IoT-Bot-2024         & 74.5\% & 1  & -- & -- & --        & 0/0/1 \\
cPacket-IDS-2026     & 68\%   & 1  & -- & -- & --        & 0/0/1 \\
BCCC-DarkNet-2025    & not audited & 1 & -- & -- & --    & 0/0/1 \\
Own captures         & varies & 4  & 0 & 3/0/1 & 99--99.99\% & 0/4/0 \\
\bottomrule
\end{tabular}
\end{table}

\section{Checklist, Limitations and Ethics}
\label{sec:checklist}

\textbf{Checklist.} Each item targets one class of Table~\ref{tab:taxonomy} and needs only the
released CSV files.
(T1) Drop identifier and time columns (timestamps, flow IDs, addresses, ports) before any split.
(T2) Scan \emph{every} numeric feature for values in epoch range, not only the timestamp column, and
report the share of flows affected; set undefined values to a neutral constant or drop the feature.
On Cloud-DDoS-2024, dropping all IAT features cost nothing (61.3\% either way).
(T3) Test whether the capture time of benign flows can be regressed from the features; a high $R^2$
after T1--T2 points to a monotone proxy.
(T4) Compare benign traffic inside and outside the attack windows, and report false-positive rates
per window as well as globally.
(T5) Compare a random with a time-blocked split, add a protocol that holds out later captures or whole attack
families, and report the detection rate at a fixed benign FPR, per held-out group, with confidence intervals.
Our leak checker runs all five checks on any flow CSV and writes a one-page report.

\textbf{Threats.} We measure the effect of the leak on all four BCCC releases we audited, but run the injection and
transform experiments only on Cloud-DDoS-2024. We have not checked BCCC-CSE-CIC-IDS2018 (we audited the original
CICFlowMeter release). The effect on any other release cannot be predicted from its leak rate
(Section~\ref{sec:leak}). For T3 and T5 we measure how strong each channel is (Section~\ref{sec:audit}), not
what it does to detectors on its own. The Cloud-DDoS-2024 family grouping is ours and is not recovered by feature clustering (ARI 0.02);
scenario and later-day holdouts need no grouping. That dataset labels scenarios, not tools, so a
held-out family there is an unseen behaviour, not an unseen tool. Models are not tuned, since tuning on
held-out families would leak them. Published studies we flag may have removed IAT fields without
saying so.
Our fix sets undefined IATs to 0, which is itself a visible value: it still tells a model that a direction had one
packet, as the packet counts do. Stage 2 fixes the threshold on benign validation flows from the same capture, so the
false-positive rates say nothing about another network.

\textbf{Ethics and disclosure.} We use only datasets released for research and the published CIC-IDS2017 packet capture.
We captured no traffic, attacked no system and involved no human subjects. We redistribute no dataset rows; the artefact contains code, configuration and aggregate results. The
fault we study affects research data, not the security of a deployed system, so publishing it puts no users at risk.
We reported the bug to the NTLFlowLyzer maintainers on December 23, 2026.
Many published results may be affected, and their authors could not have known: the affected columns have
ordinary names and plausible descriptions. We therefore report how many studies are exposed, state that we cannot
attribute any single result to the leak, and name individual papers only as examples of a stated setup.

\textbf{Artefact.} The artefact contains the leak checker with its dataset configurations and tests on synthetic leaks, the
five-line patch, the scripts for every experiment, and the aggregate results behind each table and
figure. It is available at \url{https://github.com/mdkamrulhasan/timestamp-leakage-ids}.

\textbf{Use of generative AI.} Claude (Anthropic) was used to help write the experiment and analysis code, search the
literature, and draft and edit the text and figures. The author ran the experiments and takes full responsibility for
the content.

\textbf{Acknowledgements.} The experiments ran on Clipper, the high-performance computing cluster of Grand Valley State
University.

\section{Conclusion}
\label{sec:conclusion}

Capture time leaks into flow features in at least five ways, and the subtlest is a flow meter that
writes an absolute timestamp where an inter-arrival time is undefined. All four BCCC releases we audited carry
this fault, and patching it alone removes the leak. It raised unseen-attack detection by tree ensembles on two
releases, by up to 45 points, and lowered it on a third, by up to 82 points; on our main testbed, neural
models escape it only under some input transforms. Leaky results therefore have to be rerun, not adjusted. Fixing the features was free
where we tested it, but the capture schedule can still separate benign traffic recorded during attacks from the
rest, so it must be measured and reported per dataset. With our leak checker, the
audit takes minutes on most flow datasets.

\bibliographystyle{splncs04}
\bibliography{refs}

\appendix
\section{Full Results}
\label{sec:appendix}

This appendix gives the numbers behind the figures of Sections~\ref{sec:leak} and~\ref{sec:confound}, with the spread
over seeds. Table~\ref{tab:folds} lists every held-out family of the comparison across releases, Table~\ref{tab:injectfull}
the injection study, Table~\ref{tab:transformfull} the model and transform sweep, and Table~\ref{tab:confoundfull} the
confounding tests.

\begin{table}[!htbp]
\centering
\caption{Every held-out family: detection rate (\%) at 1\% benign FPR with leaky and fixed IAT features. Mean $\pm$ standard deviation over three seeds.}
\label{tab:folds}
\scriptsize
\setlength{\tabcolsep}{2pt}
\begin{tabular}{@{}l cc cc cc cc@{}}
\toprule
& \multicolumn{2}{c}{LR} & \multicolumn{2}{c}{RF} & \multicolumn{2}{c}{XGBoost} & \multicolumn{2}{c}{MLP} \\
\cmidrule(lr){2-3}\cmidrule(lr){4-5}\cmidrule(lr){6-7}\cmidrule(lr){8-9}
Held out & leaky & fixed & leaky & fixed & leaky & fixed & leaky & fixed \\
\midrule
\multicolumn{9}{@{}l}{\textit{Cloud-DDoS-2024}} \\
SYN & 68.9\,{\tiny$\pm$0.2} & 68.6\,{\tiny$\pm$0.1} & 75.4\,{\tiny$\pm$0.1} & 76.5\,{\tiny$\pm$0.3} & 78.2\,{\tiny$\pm$0.8} & 78.4\,{\tiny$\pm$0.1} & 74.7\,{\tiny$\pm$2.4} & 76.1\,{\tiny$\pm$0.4} \\
ACK/RST & 68.9\,{\tiny$\pm$0.1} & 69.2\,{\tiny$\pm$0.0} & 80.8\,{\tiny$\pm$0.1} & 79.6\,{\tiny$\pm$0.2} & 88.6\,{\tiny$\pm$0.0} & 82.6\,{\tiny$\pm$0.3} & 77.3\,{\tiny$\pm$0.5} & 78.5\,{\tiny$\pm$0.9} \\
Bypass & 3.9\,{\tiny$\pm$0.0} & 3.9\,{\tiny$\pm$0.0} & 98.8\,{\tiny$\pm$0.0} & 4.2\,{\tiny$\pm$0.0} & 99.0\,{\tiny$\pm$0.0} & 4.3\,{\tiny$\pm$0.0} & 4.1\,{\tiny$\pm$0.1} & 4.2\,{\tiny$\pm$0.1} \\
Misc & 67.9\,{\tiny$\pm$0.1} & 68.1\,{\tiny$\pm$0.1} & 75.7\,{\tiny$\pm$0.4} & 76.6\,{\tiny$\pm$0.1} & 75.0\,{\tiny$\pm$0.4} & 79.6\,{\tiny$\pm$0.1} & 73.6\,{\tiny$\pm$0.4} & 75.8\,{\tiny$\pm$0.2} \\
\midrule
\multicolumn{9}{@{}l}{\textit{CIC-IDS2017}} \\
DoS & 19.2\,{\tiny$\pm$0.7} & 25.3\,{\tiny$\pm$1.3} & 46.2\,{\tiny$\pm$0.3} & 42.5\,{\tiny$\pm$1.4} & 45.5\,{\tiny$\pm$9.1} & 5.5\,{\tiny$\pm$0.6} & 20.8\,{\tiny$\pm$4.3} & 18.0\,{\tiny$\pm$8.5} \\
DDoS & 78.9\,{\tiny$\pm$1.4} & 11.8\,{\tiny$\pm$1.2} & 99.4\,{\tiny$\pm$0.1} & 0.0\,{\tiny$\pm$0.0} & 92.6\,{\tiny$\pm$6.6} & 0.0\,{\tiny$\pm$0.0} & 56.1\,{\tiny$\pm$30.0} & 50.8\,{\tiny$\pm$12.2} \\
PortScan & 4.8\,{\tiny$\pm$1.5} & 51.1\,{\tiny$\pm$0.1} & 98.4\,{\tiny$\pm$0.0} & 0.1\,{\tiny$\pm$0.0} & 93.6\,{\tiny$\pm$7.0} & 0.4\,{\tiny$\pm$0.0} & 76.4\,{\tiny$\pm$25.8} & 75.1\,{\tiny$\pm$17.9} \\
Brute force & 16.5\,{\tiny$\pm$1.3} & 17.3\,{\tiny$\pm$0.0} & 0.7\,{\tiny$\pm$0.2} & 6.4\,{\tiny$\pm$4.5} & 1.5\,{\tiny$\pm$0.9} & 2.9\,{\tiny$\pm$0.0} & 3.3\,{\tiny$\pm$4.7} & 2.5\,{\tiny$\pm$0.1} \\
Web & 0.0\,{\tiny$\pm$0.0} & 0.1\,{\tiny$\pm$0.0} & 42.5\,{\tiny$\pm$5.7} & 0.0\,{\tiny$\pm$0.0} & 48.6\,{\tiny$\pm$0.8} & 3.6\,{\tiny$\pm$2.2} & 0.0\,{\tiny$\pm$0.0} & 0.0\,{\tiny$\pm$0.0} \\
Botnet & 73.8\,{\tiny$\pm$0.0} & 70.9\,{\tiny$\pm$0.0} & 71.5\,{\tiny$\pm$0.2} & 70.6\,{\tiny$\pm$0.0} & 69.8\,{\tiny$\pm$0.4} & 69.5\,{\tiny$\pm$0.0} & 70.7\,{\tiny$\pm$0.0} & 70.7\,{\tiny$\pm$0.0} \\
\midrule
\multicolumn{9}{@{}l}{\textit{IoT-Bot-2024}} \\
Gafgyt & 100.0\,{\tiny$\pm$0.0} & 100.0\,{\tiny$\pm$0.0} & 100.0\,{\tiny$\pm$0.0} & 100.0\,{\tiny$\pm$0.0} & 100.0\,{\tiny$\pm$0.0} & 100.0\,{\tiny$\pm$0.0} & 100.0\,{\tiny$\pm$0.0} & 100.0\,{\tiny$\pm$0.0} \\
Mirai & 9.6\,{\tiny$\pm$1.0} & 8.9\,{\tiny$\pm$0.1} & 30.3\,{\tiny$\pm$14.2} & 11.6\,{\tiny$\pm$1.0} & 22.0\,{\tiny$\pm$12.3} & 22.2\,{\tiny$\pm$12.6} & 9.3\,{\tiny$\pm$0.5} & 11.0\,{\tiny$\pm$0.1} \\
\midrule
\multicolumn{9}{@{}l}{\textit{cPacket-IDS-2026}} \\
hping3 & 74.9\,{\tiny$\pm$0.0} & 74.9\,{\tiny$\pm$0.0} & 0.1\,{\tiny$\pm$0.0} & 80.2\,{\tiny$\pm$0.2} & 3.8\,{\tiny$\pm$0.3} & 80.6\,{\tiny$\pm$0.2} & 74.9\,{\tiny$\pm$0.0} & 75.0\,{\tiny$\pm$0.0} \\
slowhttptest & 97.6\,{\tiny$\pm$0.0} & 97.7\,{\tiny$\pm$0.0} & 7.0\,{\tiny$\pm$5.4} & 98.1\,{\tiny$\pm$0.0} & 10.5\,{\tiny$\pm$0.0} & 98.2\,{\tiny$\pm$0.0} & 98.0\,{\tiny$\pm$0.0} & 98.0\,{\tiny$\pm$0.0} \\
Slowloris & 97.9\,{\tiny$\pm$0.0} & 97.9\,{\tiny$\pm$0.0} & 3.2\,{\tiny$\pm$0.0} & 99.0\,{\tiny$\pm$0.0} & 73.0\,{\tiny$\pm$10.1} & 99.1\,{\tiny$\pm$0.0} & 98.5\,{\tiny$\pm$0.0} & 98.5\,{\tiny$\pm$0.0} \\
MHDDoS & 92.5\,{\tiny$\pm$0.1} & 92.9\,{\tiny$\pm$0.2} & 36.9\,{\tiny$\pm$42.5} & 96.3\,{\tiny$\pm$0.0} & 7.0\,{\tiny$\pm$0.0} & 97.0\,{\tiny$\pm$0.0} & 95.6\,{\tiny$\pm$1.4} & 96.5\,{\tiny$\pm$0.1} \\
\bottomrule
\end{tabular}
\end{table}

\begin{table}[!htbp]
\centering
\caption{Injection study on Cloud-DDoS-2024 (Fig.~\ref{fig:inject}): detection rate (\%) at the threshold set for 1\% benign FPR when a share $p$ of flows carries its capture time. Mean $\pm$ standard deviation over three seeds. In the last block, LR and the MLP at $p=100\%$ flag 12\% and 3\% of the benign test flows.}
\label{tab:injectfull}
\scriptsize
\setlength{\tabcolsep}{3pt}
\begin{tabular}{@{}l cccccc@{}}
\toprule
Model & $p=0\%$ & $p=1\%$ & $p=5\%$ & $p=20\%$ & $p=69\%$ & $p=100\%$ \\
\midrule
\multicolumn{7}{@{}l}{\textit{Random split}} \\
LR & 87.1\,{\tiny$\pm$0.0} & 87.1\,{\tiny$\pm$0.0} & 87.1\,{\tiny$\pm$0.0} & 87.1\,{\tiny$\pm$0.0} & 87.1\,{\tiny$\pm$0.0} & 87.4\,{\tiny$\pm$0.0} \\
RF & 91.8\,{\tiny$\pm$1.4} & 92.6\,{\tiny$\pm$1.7} & 92.3\,{\tiny$\pm$1.2} & 92.6\,{\tiny$\pm$1.4} & 94.5\,{\tiny$\pm$0.1} & 96.3\,{\tiny$\pm$0.1} \\
XGBoost & 91.7\,{\tiny$\pm$0.0} & 91.8\,{\tiny$\pm$0.1} & 92.0\,{\tiny$\pm$0.0} & 92.4\,{\tiny$\pm$0.0} & 94.8\,{\tiny$\pm$0.1} & 96.8\,{\tiny$\pm$0.0} \\
MLP & 90.8\,{\tiny$\pm$0.1} & 90.4\,{\tiny$\pm$0.3} & 90.6\,{\tiny$\pm$0.1} & 90.6\,{\tiny$\pm$0.1} & 90.9\,{\tiny$\pm$0.6} & 95.8\,{\tiny$\pm$0.2} \\
IF & 0.2\,{\tiny$\pm$0.0} & 0.3\,{\tiny$\pm$0.0} & 0.3\,{\tiny$\pm$0.0} & 0.3\,{\tiny$\pm$0.0} & 0.2\,{\tiny$\pm$0.0} & 0.2\,{\tiny$\pm$0.0} \\
\midrule
\multicolumn{7}{@{}l}{\textit{Unseen families}} \\
LR & 52.4\,{\tiny$\pm$0.0} & 52.4\,{\tiny$\pm$0.0} & 52.4\,{\tiny$\pm$0.0} & 52.3\,{\tiny$\pm$0.0} & 52.3\,{\tiny$\pm$0.0} & 52.7\,{\tiny$\pm$0.0} \\
RF & 59.4\,{\tiny$\pm$0.9} & 59.8\,{\tiny$\pm$0.8} & 61.0\,{\tiny$\pm$1.1} & 64.5\,{\tiny$\pm$0.6} & 68.9\,{\tiny$\pm$1.0} & 69.3\,{\tiny$\pm$0.2} \\
XGBoost & 61.2\,{\tiny$\pm$0.0} & 61.3\,{\tiny$\pm$0.0} & 61.7\,{\tiny$\pm$0.5} & 65.9\,{\tiny$\pm$0.1} & 64.0\,{\tiny$\pm$7.5} & 75.4\,{\tiny$\pm$0.4} \\
MLP & 58.5\,{\tiny$\pm$0.5} & 58.6\,{\tiny$\pm$0.6} & 58.0\,{\tiny$\pm$0.8} & 58.4\,{\tiny$\pm$0.4} & 57.8\,{\tiny$\pm$0.5} & 90.9\,{\tiny$\pm$0.2} \\
IF & 0.5\,{\tiny$\pm$0.0} & 0.7\,{\tiny$\pm$0.0} & 0.5\,{\tiny$\pm$0.0} & 0.5\,{\tiny$\pm$0.0} & 0.6\,{\tiny$\pm$0.1} & 0.5\,{\tiny$\pm$0.0} \\
\midrule
\multicolumn{7}{@{}l}{\textit{Unseen families, released values replayed}} \\
LR & -- & 52.5\,{\tiny$\pm$0.0} & 52.4\,{\tiny$\pm$0.0} & 52.4\,{\tiny$\pm$0.1} & 52.3\,{\tiny$\pm$0.1} & -- \\
RF & -- & 60.5\,{\tiny$\pm$0.8} & 61.7\,{\tiny$\pm$0.6} & 65.7\,{\tiny$\pm$0.0} & 82.6\,{\tiny$\pm$0.0} & -- \\
XGBoost & -- & 61.3\,{\tiny$\pm$0.1} & 62.0\,{\tiny$\pm$0.9} & 68.1\,{\tiny$\pm$0.3} & 85.3\,{\tiny$\pm$0.2} & -- \\
MLP & -- & 58.3\,{\tiny$\pm$0.4} & 58.2\,{\tiny$\pm$0.6} & 58.2\,{\tiny$\pm$0.6} & 56.9\,{\tiny$\pm$0.3} & -- \\
\midrule
\multicolumn{7}{@{}l}{\textit{Later day, usual training set}} \\
LR & 47.4\,{\tiny$\pm$0.1} & 46.9\,{\tiny$\pm$0.1} & 47.4\,{\tiny$\pm$0.4} & 47.1\,{\tiny$\pm$0.3} & 47.3\,{\tiny$\pm$0.2} & 62.7\,{\tiny$\pm$0.6} \\
RF & 45.0\,{\tiny$\pm$1.5} & 45.5\,{\tiny$\pm$2.0} & 44.8\,{\tiny$\pm$1.4} & 35.7\,{\tiny$\pm$1.7} & 12.9\,{\tiny$\pm$0.2} & 0.0\,{\tiny$\pm$0.0} \\
XGBoost & 49.2\,{\tiny$\pm$0.1} & 49.3\,{\tiny$\pm$0.2} & 48.9\,{\tiny$\pm$0.1} & 46.9\,{\tiny$\pm$2.4} & 14.6\,{\tiny$\pm$0.2} & 0.0\,{\tiny$\pm$0.0} \\
MLP & 42.4\,{\tiny$\pm$0.5} & 43.1\,{\tiny$\pm$1.8} & 42.4\,{\tiny$\pm$1.3} & 40.6\,{\tiny$\pm$0.2} & 41.2\,{\tiny$\pm$0.6} & 0.7\,{\tiny$\pm$0.3} \\
IF & 2.9\,{\tiny$\pm$0.0} & 2.7\,{\tiny$\pm$0.1} & 2.6\,{\tiny$\pm$0.2} & 2.6\,{\tiny$\pm$0.1} & 2.6\,{\tiny$\pm$0.1} & 2.6\,{\tiny$\pm$0.2} \\
\midrule
\multicolumn{7}{@{}l}{\textit{Later day, training cut before the held-out attacks}} \\
LR & 48.8\,{\tiny$\pm$0.2} & 48.6\,{\tiny$\pm$0.2} & 48.7\,{\tiny$\pm$0.1} & 48.6\,{\tiny$\pm$0.1} & 48.6\,{\tiny$\pm$0.0} & 95.8\,{\tiny$\pm$0.0} \\
RF & 48.6\,{\tiny$\pm$1.8} & 48.2\,{\tiny$\pm$2.0} & 48.0\,{\tiny$\pm$1.9} & 45.2\,{\tiny$\pm$2.5} & 23.5\,{\tiny$\pm$11.4} & 0.2\,{\tiny$\pm$0.0} \\
XGBoost & 49.9\,{\tiny$\pm$0.4} & 50.0\,{\tiny$\pm$0.8} & 51.0\,{\tiny$\pm$0.4} & 52.0\,{\tiny$\pm$0.6} & 40.8\,{\tiny$\pm$0.5} & 37.4\,{\tiny$\pm$0.7} \\
MLP & 43.2\,{\tiny$\pm$2.0} & 44.5\,{\tiny$\pm$3.0} & 43.4\,{\tiny$\pm$2.4} & 44.9\,{\tiny$\pm$1.8} & 42.7\,{\tiny$\pm$1.2} & 71.6\,{\tiny$\pm$3.7} \\
IF & 3.2\,{\tiny$\pm$0.1} & 3.0\,{\tiny$\pm$0.2} & 2.8\,{\tiny$\pm$0.2} & 2.9\,{\tiny$\pm$0.1} & 2.8\,{\tiny$\pm$0.1} & 3.0\,{\tiny$\pm$0.1} \\
\bottomrule
\end{tabular}
\end{table}

\begin{table}[!htbp]
\centering
\caption{Model and input-transform sweep on Cloud-DDoS-2024 (Fig.~\ref{fig:transform}): detection rate (\%) at 1\% benign FPR. Mean $\pm$ standard deviation over three seeds.}
\label{tab:transformfull}
\scriptsize
\setlength{\tabcolsep}{3pt}
\begin{tabular}{@{}ll cc cc cc@{}}
\toprule
& & \multicolumn{2}{c}{Random} & \multicolumn{2}{c}{Unseen families} & \multicolumn{2}{c}{Held-out Bypass} \\
\cmidrule(lr){3-4}\cmidrule(lr){5-6}\cmidrule(lr){7-8}
Model & Input & leaky & fixed & leaky & fixed & leaky & fixed \\
\midrule
LR & raw & 87.9\,{\tiny$\pm$0.0} & 87.8\,{\tiny$\pm$0.0} & 52.9\,{\tiny$\pm$0.0} & 53.0\,{\tiny$\pm$0.0} & 4.0\,{\tiny$\pm$0.0} & 3.9\,{\tiny$\pm$0.0} \\
 & signed-log & 87.1\,{\tiny$\pm$0.0} & 87.1\,{\tiny$\pm$0.0} & 52.4\,{\tiny$\pm$0.0} & 52.4\,{\tiny$\pm$0.0} & 3.9\,{\tiny$\pm$0.0} & 3.9\,{\tiny$\pm$0.0} \\
 & quantile & 86.1\,{\tiny$\pm$0.0} & 88.3\,{\tiny$\pm$0.0} & 50.2\,{\tiny$\pm$0.0} & 53.6\,{\tiny$\pm$0.0} & 3.4\,{\tiny$\pm$0.0} & 4.0\,{\tiny$\pm$0.0} \\
\midrule
XGBoost & raw & 96.4\,{\tiny$\pm$0.1} & 91.7\,{\tiny$\pm$0.0} & 85.2\,{\tiny$\pm$0.2} & 61.2\,{\tiny$\pm$0.0} & 99.0\,{\tiny$\pm$0.0} & 4.3\,{\tiny$\pm$0.0} \\
 & signed-log & 96.6\,{\tiny$\pm$0.0} & 91.7\,{\tiny$\pm$0.1} & 89.1\,{\tiny$\pm$0.1} & 61.2\,{\tiny$\pm$0.0} & 99.5\,{\tiny$\pm$0.0} & 4.3\,{\tiny$\pm$0.0} \\
 & quantile & 96.4\,{\tiny$\pm$0.1} & 91.8\,{\tiny$\pm$0.0} & 85.2\,{\tiny$\pm$0.1} & 61.2\,{\tiny$\pm$0.0} & 99.1\,{\tiny$\pm$0.1} & 4.3\,{\tiny$\pm$0.0} \\
\midrule
LightGBM & raw & 96.6\,{\tiny$\pm$0.0} & 91.9\,{\tiny$\pm$0.0} & 83.1\,{\tiny$\pm$0.2} & 61.3\,{\tiny$\pm$0.1} & 98.8\,{\tiny$\pm$0.0} & 4.3\,{\tiny$\pm$0.0} \\
 & signed-log & 96.6\,{\tiny$\pm$0.0} & 91.9\,{\tiny$\pm$0.0} & 89.5\,{\tiny$\pm$0.1} & 61.3\,{\tiny$\pm$0.0} & 99.5\,{\tiny$\pm$0.0} & 4.3\,{\tiny$\pm$0.0} \\
 & quantile & 96.6\,{\tiny$\pm$0.0} & 91.9\,{\tiny$\pm$0.0} & 83.9\,{\tiny$\pm$0.3} & 61.3\,{\tiny$\pm$0.0} & 98.9\,{\tiny$\pm$0.1} & 4.3\,{\tiny$\pm$0.0} \\
\midrule
$k$-NN & raw & 94.8\,{\tiny$\pm$0.0} & 90.1\,{\tiny$\pm$0.3} & 84.3\,{\tiny$\pm$0.0} & 57.5\,{\tiny$\pm$0.5} & 98.9\,{\tiny$\pm$0.0} & 4.0\,{\tiny$\pm$0.0} \\
 & signed-log & 93.6\,{\tiny$\pm$0.2} & 89.7\,{\tiny$\pm$0.2} & 85.8\,{\tiny$\pm$0.7} & 56.7\,{\tiny$\pm$0.4} & 99.1\,{\tiny$\pm$0.1} & 4.0\,{\tiny$\pm$0.0} \\
 & quantile & 94.9\,{\tiny$\pm$0.2} & 89.7\,{\tiny$\pm$0.1} & 59.2\,{\tiny$\pm$0.3} & 56.3\,{\tiny$\pm$0.4} & 4.1\,{\tiny$\pm$0.0} & 4.0\,{\tiny$\pm$0.0} \\
\midrule
MLP & raw & 90.1\,{\tiny$\pm$0.1} & 90.5\,{\tiny$\pm$0.3} & 58.4\,{\tiny$\pm$0.3} & 58.4\,{\tiny$\pm$0.2} & 4.0\,{\tiny$\pm$0.0} & 4.0\,{\tiny$\pm$0.0} \\
 & signed-log & 90.1\,{\tiny$\pm$0.4} & 90.7\,{\tiny$\pm$0.0} & 57.5\,{\tiny$\pm$0.9} & 58.8\,{\tiny$\pm$0.2} & 4.0\,{\tiny$\pm$0.0} & 4.2\,{\tiny$\pm$0.0} \\
 & quantile & 95.3\,{\tiny$\pm$0.3} & 90.3\,{\tiny$\pm$0.1} & 81.3\,{\tiny$\pm$11.0} & 58.7\,{\tiny$\pm$0.1} & 67.5\,{\tiny$\pm$45.0} & 4.2\,{\tiny$\pm$0.1} \\
\midrule
FT-Transformer & raw & 90.7\,{\tiny$\pm$0.4} & 90.9\,{\tiny$\pm$0.6} & 59.6\,{\tiny$\pm$1.3} & 59.7\,{\tiny$\pm$0.7} & 4.2\,{\tiny$\pm$0.1} & 4.1\,{\tiny$\pm$0.1} \\
 & signed-log & 90.9\,{\tiny$\pm$1.3} & 91.0\,{\tiny$\pm$0.2} & 60.6\,{\tiny$\pm$0.8} & 60.2\,{\tiny$\pm$0.1} & 4.4\,{\tiny$\pm$0.3} & 4.3\,{\tiny$\pm$0.0} \\
 & quantile & 95.9\,{\tiny$\pm$0.3} & 90.7\,{\tiny$\pm$0.4} & 88.4\,{\tiny$\pm$1.2} & 60.1\,{\tiny$\pm$0.1} & 99.4\,{\tiny$\pm$0.2} & 4.2\,{\tiny$\pm$0.0} \\
\bottomrule
\end{tabular}
\end{table}

\begin{table}[!htbp]
\centering
\caption{Schedule confounding on fixed features (Fig.~\ref{fig:confound}). In: share of benign flows inside attack windows (\%). AUROC: benign flows inside vs.\ outside the windows, hour-matched, and for placebo windows. FPR ratio: inside over outside, 60-minute blocked split, with 95\% CI. Last columns: in-window FPR (\%) of gradient boosting trained with benign flows from inside the windows, from outside, or from both.}
\label{tab:confoundfull}
\scriptsize
\setlength{\tabcolsep}{2.5pt}
\begin{tabular}{@{}l r cc cc ccc@{}}
\toprule
& & \multicolumn{2}{c}{AUROC} & \multicolumn{2}{c}{FPR ratio} & \multicolumn{3}{c}{Retrained on} \\
\cmidrule(lr){3-4}\cmidrule(lr){5-6}\cmidrule(lr){7-9}
Release & In & windows & placebo & boosting & Isol.\ Forest & in & out & both \\
\midrule
Cloud-DDoS-2024 & 17 & 0.92 & 0.72 & 6.8 [3.7, 13.3] & 2.3 [1.4, 3.5] & 0.1 & 3.1 & 2.6 \\
BCCC-CIC-IDS2017 & 32 & 0.59 & 0.58 & 1.7 [0.8, 4.2] & 1.0 [0.8, 1.3] & 0.3 & 0.7 & 0.3 \\
cPacket-IDS-2026 & 46 & 0.86 & 0.60 & 0.4 [0.4, 0.5] & 1.5 [1.4, 1.8] & 0.7 & 0.7 & 0.7 \\
IoT-Bot-2024 & 84 & 0.96 & 0.83 & 22.8 [18.4, 29.0] & 0.4 [0.3, 0.6] & 27.0 & 26.7 & 29.9 \\
CSE-CIC-IDS2018 & 25 & 0.68 & 0.58 & 4.7 [4.0, 5.6] & 0.8 [0.6, 0.9] & 13.2 & 13.5 & 20.9 \\
NF-UNSW-NB15-v3 & 58 & 0.75 & 0.72 & 1.6 [1.4, 2.0] & 1.4 [1.2, 1.7] & 1.2 & 1.9 & 1.4 \\
\bottomrule
\end{tabular}
\end{table}

\end{document}